\documentclass[twocolumn, sn-mathphys-num]{sn-jnl}
\usepackage[numbers,sort&compress]{natbib}
\usepackage{doi}
\usepackage{graphicx}
\usepackage{multirow}
\usepackage{amsmath,amssymb,amsfonts}
\usepackage[T1]{fontenc}
\DeclareUnicodeCharacter{2009}{\,}
\DeclareUnicodeCharacter{202F}{\,}
\usepackage{amsthm}
\usepackage{xcolor}
\usepackage{textcomp}
\usepackage{booktabs}
\usepackage{times}
\usepackage{gensymb}
\usepackage{subfig}
\usepackage{textgreek}
\usepackage{array}
\providecommand{\DunitIn}{$10^{-9}$\,m$^{2}$\,s$^{-1}$}
\providecommand{\xv}{\mathbf{x}}
\providecommand{\one}{\mathbf{1}}
\providecommand{\Pj}{\big(\mathbf{I}-\xv\one^{\top}\big)}
\providecommand{\PjT}{\big(\mathbf{I}-\one\xv^{\top}\big)}
\providecommand{\note}[1]{\section*{Supplementary Note #1}}
\graphicspath{{figures/}}
\newcommand{\tabSmatrices}{%
\begin{tabular}{lrrrr}
\toprule
\multicolumn{5}{l}{$\boldsymbol{\Delta}$}\\
 & Co & Ni & Cr & Mn\\
\midrule
Co & $+2.01$\,(2) & $-0.34$\,(1) & $-0.38$\,(2) & $-0.16$\,(2)\\
Ni & $-0.29$\,(1) & $+1.85$\,(1) & $-0.05$\,(2) & $-0.13$\,(1)\\
Cr & $-0.03$\,(2) & $+0.24$\,(1) & $+2.33$\,(2) & $+0.34$\,(2)\\
Mn & $+0.17$\,(1) & $+0.16$\,(2) & $+0.33$\,(2) & $+2.15$\,(2)\\
\midrule
\multicolumn{5}{l}{$\boldsymbol{\Gamma}$}\\
 & Co & Ni & Cr & Mn\\
\midrule
Co & $+1.406$\,(13) & $+0.584$\,(7) & $+0.686$\,(3) & $-0.035$\,(7)\\
Ni & $+0.525$\,(7) & $+1.548$\,(11) & $+0.260$\,(8) & $+0.022$\,(5)\\
Cr & $+0.183$\,(8) & $-0.184$\,(5) & $+0.809$\,(6) & $-0.675$\,(6)\\
Mn & $-0.664$\,(13) & $-0.552$\,(9) & $-0.805$\,(11) & $+1.510$\,(14)\\
\midrule
\multicolumn{5}{l}{$\mathbf{D}$}\\
 & Co & Ni & Cr & Mn\\
\midrule
Co & $+2.69$\,(5) & $+0.81$\,(3) & $+1.11$\,(2) & $-0.07$\,(3)\\
Ni & $+0.64$\,(1) & $+2.78$\,(3) & $+0.34$\,(3) & $-0.10$\,(2)\\
Cr & $+0.28$\,(2) & $-0.26$\,(3) & $+1.65$\,(1) & $-1.05$\,(2)\\
Mn & $-1.04$\,(2) & $-0.90$\,(3) & $-1.30$\,(2) & $+3.02$\,(3)\\
\midrule
\multicolumn{5}{l}{$\mathbf{D}^{\infty}=\mathbf{D}+D_{\mathrm{YH}}\mathbf{I}$}\\
 & Co & Ni & Cr & Mn\\
\midrule
Co & $+2.75$ & $+0.81$ & $+1.11$ & $-0.07$\\
Ni & $+0.64$ & $+2.84$ & $+0.34$ & $-0.10$\\
Cr & $+0.28$ & $-0.26$ & $+1.70$ & $-1.05$\\
Mn & $-1.04$ & $-0.90$ & $-1.30$ & $+3.08$\\
\botrule
\end{tabular}}

\newcommand{\tabSrheaGamma}{%
\begin{tabular}{lrrrrrrrr}
\toprule
 & Cr & Hf & Mo & Nb & Ta & Ti & V & W\\
\midrule
Cr & $+0.98$ & $-0.04$ & $+0.04$ & $-0.01$ & $-0.06$ & $-0.06$ & $-0.08$ & $+0.04$\\
Hf & $-0.03$ & $+1.04$ & $-0.11$ & $-0.01$ & $+0.05$ & $-0.01$ & $+0.05$ & $-0.05$\\
Mo & $+0.12$ & $-0.04$ & $+1.20$ & $+0.08$ & $+0.03$ & $-0.01$ & $+0.04$ & $+0.15$\\
Nb & $+0.05$ & $+0.04$ & $+0.05$ & $+1.03$ & $+0.02$ & $+0.07$ & $+0.04$ & $+0.05$\\
Ta & $-0.12$ & $-0.03$ & $-0.12$ & $-0.10$ & $+0.92$ & $-0.04$ & $-0.10$ & $-0.16$\\
Ti & $-0.07$ & $-0.03$ & $-0.10$ & $-0.00$ & $+0.01$ & $+1.02$ & $-0.01$ & $-0.09$\\
V & $-0.09$ & $+0.03$ & $-0.05$ & $-0.03$ & $-0.05$ & $-0.01$ & $+0.96$ & $-0.06$\\
W & $+0.03$ & $-0.07$ & $+0.06$ & $-0.02$ & $-0.10$ & $-0.09$ & $-0.05$ & $+0.99$\\
\botrule
\end{tabular}}

\newcommand{\tabSrheaD}{%
\begin{tabular}{lrrrrrrrr}
\toprule
 & Cr & Hf & Mo & Nb & Ta & Ti & V & W\\
\midrule
Cr & $+4.94$ & $-0.16$ & $+0.05$ & $-0.09$ & $-0.24$ & $-0.26$ & $-0.38$ & $+0.11$\\
Hf & $-0.27$ & $+3.29$ & $-0.26$ & $-0.04$ & $+0.17$ & $-0.20$ & $-0.07$ & $-0.10$\\
Mo & $+0.13$ & $-0.05$ & $+4.42$ & $+0.20$ & $+0.12$ & $-0.09$ & $-0.04$ & $+0.40$\\
Nb & $-0.09$ & $+0.14$ & $+0.07$ & $+3.74$ & $+0.05$ & $+0.07$ & $-0.06$ & $+0.10$\\
Ta & $-0.50$ & $-0.00$ & $-0.33$ & $-0.29$ & $+3.11$ & $-0.18$ & $-0.44$ & $-0.32$\\
Ti & $-0.31$ & $-0.12$ & $-0.32$ & $-0.01$ & $+0.10$ & $+4.27$ & $-0.13$ & $-0.25$\\
V & $-0.47$ & $+0.08$ & $-0.31$ & $-0.19$ & $-0.25$ & $-0.14$ & $+4.56$ & $-0.22$\\
W & $-0.17$ & $-0.13$ & $+0.02$ & $-0.10$ & $-0.17$ & $-0.29$ & $-0.26$ & $+3.33$\\
\botrule
\end{tabular}}

\newcommand{\tabSestimators}{%
\begin{tabular}{lrrrr}
\toprule
Estimator & $\gamma_1$ & $\gamma_2$ & $\gamma_3$ & $\gamma_4$\\
\midrule
Structure factor, five replicas & 0.422\,(6) & 0.949\,(12) & 1.454\,(7) & 2.449\,(11)\\
Structure factor, replica 1 & 0.442 & 0.981 & 1.472 & 2.457\\
Subvolume counting, replica 1 & 0.475\,(8) & 0.935\,(24) & 1.362\,(29) & 2.396\,(81)\\
Corrected RDF integration, replica 1 & 0.445 & 0.942 & 1.426 & 2.429\\
Semi-grand-canonical response & 0.404 & 0.975 & 1.478 & 2.427\\
Relaxation method, $\mathbf{F}(k,0)$ & 0.446 & 0.955 & 1.429 & 2.408\\
\midrule
CALPHAD (TCHEA8) & 0.633 & 0.999 & 1.179 & 1.881\\
Ideal mixture & 1 & 1 & 1 & 1\\
\botrule
\end{tabular}}

\newcommand{\tabSthermo}{%
\begin{tabular}{lll}
\toprule
Quantity & Value & Definition\\
\midrule
$S_{NN}(0)$ & $0.0199\pm0.0001$ & Eq.~(\ref{eq:s_comp})\\
$\kappa_{T,\Delta\mu}$ ($10^{-11}$\,Pa$^{-1}$) & $1.16\pm0.01$ & Eq.~(\ref{eq:s_comp})\\
$\kappa_T$ ($10^{-11}$\,Pa$^{-1}$) & $1.05\pm0.01$ & Eq.~(\ref{eq:s_comp})\\
$\bar V_\alpha$ (\AA$^3$), Co, Ni, Cr, Fe, Mn & 11.98, 12.63, 13.03, 13.14, 13.77 & Eq.~(\ref{eq:s_vbar})\\
Eigenvalues of $\Hm$ & 2.51, 5.38, 10.66, 30.88 & Eq.~(\ref{eq:s_H})\\
Eigenvalues of $\Hm^{V}$ & 2.69, 5.39, 10.88, 31.15 & Eq.~(\ref{eq:s_HV})\\
Eigenvalues of $\Hm^{\mathrm{id}}$ & 5, 5, 5, 25 & ideal mixture\\
\botrule
\end{tabular}}

\newcommand{\tabScampaigns}{%
\begin{tabular}{llllll}
\toprule
Set & Ensemble & Boxes & Mole fractions & Reference & Slope\\
\midrule
Designed, $\pm0.04$ along each $\mathbf{u}_j$ & NVT & $8\times10$~ns & 0.16--0.24 & $\Hm^{V}$ & 0.993\\
Tuning, constant pressure & NPT & $8\times10$~ns & 0.06--0.34 & $\Hm$ & 1.046\\
Tuning, constant volume & NVT & $8\times20$~ns & 0.10--0.31 & $\Hm^{V}$ & 1.055\\
\botrule
\end{tabular}}

\begin{document}

\newcommand{\Dunit}{$\times 10^{-9}$\,m$^{2}$\,s$^{-1}$}
\newcommand{\Dm}{\mathbf{D}}
\newcommand{\Del}{\boldsymbol{\Delta}}
\newcommand{\Gam}{\boldsymbol{\Gamma}}
\newcommand{\Lam}{\boldsymbol{\Lambda}}
\newcommand{\Hm}{\mathbf{H}}

\title[Complete Fick diffusion matrices of multicomponent liquid alloys]{Complete Fick diffusion matrices of multicomponent liquid alloys from equilibrium molecular dynamics}

\author*[1]{\fnm{Joni} \sur{Kaipainen}}\email{joni.kaipainen@vtt.fi}

\author[1]{\fnm{Tatu} \sur{Pinomaa}}\email{tatu.pinomaa@vtt.fi}

\affil[1]{\orgdiv{Integrated Computational Materials Engineering (ICME) group}, \orgname{VTT Technical Research Centre of Finland Ltd.}, \orgaddress{\city{Espoo}, \country{Finland}}}

\abstract{The Fick matrix of multicomponent alloy melts is rarely known and usually approximated from tracer diffusivities with the Darken construction, which neglects correlated atomic motion. We obtain the complete matrix for any number of components from equilibrium molecular dynamics, combining Onsager coefficients with a thermodynamic factor from long-wavelength composition fluctuations, and validate it against relaxation rates from the same simulations. For liquid CoCrFeMnNi modeled with a modified embedded-atom potential, to our knowledge the first five-component melt so characterized, the diffusion modes span a factor of four, whereas tracer diffusivities differ by 20\%. The thermodynamic factor sets this spread and the sign of cross-diffusion. In this strongly non-ideal melt, the Darken construction misplaces the extreme modes by 18--29\%, but it holds within 6\% in a nearly ideal nine-component refractory melt. Comparison with CALPHAD traces the deviations to the potential's Cr interactions, and the factorization allows combining simulated kinetics with assessed thermodynamics.}


\maketitle

\subsubsection*{INTRODUCTION}\label{sec:intro}

Casting, welding, and additive manufacturing of multicomponent alloys all involve composition fields in the melt that relax by diffusion~\cite{dantzig_solidification_2009,farias_molecular_2023}. In a liquid of $N$ components, the fluxes of the $N-1$ independent species respond to all $N-1$ composition gradients, and this coupling is described by an $(N-1)\times(N-1)$ matrix of Fick diffusion coefficients~\cite{kirkaldy_diffusion_1957,taylor_multicomponent_1993}. The off-diagonal elements of this Fick matrix are not merely a small correction. In phase-field simulations of ternary alloys, they significantly affect the velocity of the solid--liquid interface and the solute partition coefficients~\cite{wang_computational_2024}. They also change the growth of morphological instabilities of the solidification front in multicomponent alloys~\cite{lahiri_theoretical_2017} and can alter the solute profiles left by rapid solidification~\cite{sobolev_rapid_2023}. The Fick matrices that are used in practice, however, are rarely measured experimentally. Diffusion and mobility databases commonly assemble them from one atomic mobility per species and a CALPHAD thermodynamic factor~\cite{andersson_models_1992,andersson_thermo-calc_2002} following the multicomponent form of Darken's relation~\cite{darken_diffusion_1948} where it is assumed that the velocities of different atoms are uncorrelated. In a dense liquid, neighboring atoms do not move independently, and the effect of such cross-correlations on interdiffusion has been examined for binary metallic melts in simulations~\cite{horbach_self-diffusion_2007,hu_inter-diffusion_2017} and experiments~\cite{sondermann_influence_2016}, but rarely for melts of more than two components.

The Fick matrix carries more information than its individual elements suggest at a glance. The eigenvectors define composition patterns that diffuse independently of each other, each with a diffusivity given by the corresponding eigenvalue~\cite{toor_solution_1964,stewart_matrix_1964}. Coupling between the species rotates these patterns away from the composition axes, so that a species can diffuse against its own concentration gradient and the diffusion path through composition space is curved~\cite{kirkaldy_diffusion_1957,kirkaldy_diffusion_1963,taylor_multicomponent_1993}. In a high-entropy alloy with five or more principal elements, no species is a solvent and, in general, none is dilute. Therefore, the cross terms are not necessarily small relative to the diagonal ones, and the commonly used simplifications that hold for dilute solutions do not apply.

Experimental reference data is generally scarce. For metallic melts, quasi-elastic neutron scattering can be used to obtain the tracer diffusivities of individual species~\cite{meyer_determination_2008}, and diffusion matrices have been measured for only a few ternary melts~\cite{engelhardt_kinetic_2025}. Full matrices of up to eight components, to our knowledge, exist only for silicate melts~\cite{trial_measuring_1994,guo_multicomponent_2016,guo_multicomponent_2018}. For the equiatomic CoCrFeMnNi (Cantor) alloy~\cite{cantor_microstructural_2004,yeh_nanostructured_2004}, a paradigmatic high-entropy alloy, interdiffusion and tracer diffusion have been measured in the solid~\cite{tsai_sluggish_2013,verma_interdiffusion_2017,vaidya_bulk_2018}, whereas for the melt only tracer diffusivities from \textit{ab initio}~\cite{ding_melts_2018} and classical~\cite{zhang_homogenization_2022} molecular dynamics are currently available.

Equilibrium molecular dynamics (MD) can, however, provide the complete matrix. The Fick matrix factorizes into a kinetic part, given by Green--Kubo integrals of the correlations of the species currents, and a thermodynamic factor, given by long-wavelength composition fluctuations through Kirkwood--Buff theory. Both of these can be formulated for any number of components~\cite{zhou_green-kubo_1996,wheeler_molecular_2004,krishna_darken_2005,kirkwood_statistical_1951,oconnell_thermodynamic_1971,ben-naim_molecular_2006,kang_kirkwoodbuff_2008}. In practice, the approach has been applied to molecular mixtures of up to four components~\cite{liu_fick_2011,liu_fick_2012,guevara-carrion_fick_2020,guevara-carrion_diffusion_2021,fingerhut_thermodynamic_2020} and to binary metallic melts~\cite{horbach_self-diffusion_2007,kuhn_diffusion_2014}, with a system of equations written explicitly for the specific number of components.
For alloys, the interatomic models no longer limit the number of components. Machine-learned potentials bring near-\textit{ab initio} accuracy to simulations of large systems and long trajectories~\cite{deringer_machine_2019}, are increasingly used, for example, to predict phase diagrams~\cite{rosenbrock_machine-learned_2021,menon_electrons_2024}, and can now describe high-entropy alloys of up to nine elements~\cite{byggmastar_simple_2022,byggmastar_nine-element_2026}. The analysis must therefore handle any number of components, and of its two parts, the thermodynamic factor is the more difficult to obtain robustly, whereas the kinetic part converges within a few nanoseconds of trajectory. Kirkwood--Buff integrals obtained from radial distribution functions are typically used, yet they are highly sensitive to finite-size, ensemble and truncation effects~\cite{kruger_kirkwoodbuff_2013,ganguly_convergence_2013,milzetti_convergence_2018,dawass_finite-size_2018,simon_kirkwoodbuff_2022}, and their errors propagate directly into the Fick matrix. Alternative methods based on the small-wavevector limit of the structure factors~\cite{nichols_improved_2009,cheng_computing_2022,busselez_robust_2025,savoj_chemical_2026,wang_chemical_2026} and first-principles approaches~\cite{lee_first-principles_2026} avoid some of these problems, but they have not been used to construct Fick matrices. Mutual diffusion coefficients have also been obtained from the decay of Fourier components of the concentration~\cite{nichols_fourier_2015,dos_santos_fick_2021}, and in binary and ternary liquids this decay has been analyzed in terms of collective modes~\cite{desre_relaxation_2001,bryk_collective_2005,bryk_dynamics_2007}.

Here, we assemble these elements into a compact and general $N$ component workflow that yields the complete Fick matrix of a melt with any number of components from one set of equilibrium trajectories. The kinetic and thermodynamic factors combine into a single matrix expression, and the thermodynamic factor is taken from the long-wavelength limit of the partial structure factors, extrapolated with a matrix Ornstein--Zernike form~\cite{savoj_chemical_2026}. We test it against three alternative estimators and validate the complete matrix against relaxation rates measured directly in the same trajectories. We apply the workflow to liquid CoCrFeMnNi, described by a modified embedded-atom method (MEAM) potential~\cite{choi_understanding_2018} and referred to below as MEAM CoCrFeMnNi, and obtain what is, to our knowledge, the first five-component liquid Fick matrix from molecular dynamics simulations. Its diffusion modes spread far beyond the range of the tracer diffusivities, a spread set by the thermodynamic factor. Applied without modification to a nine-component refractory CrHfMoNbTaTiVWZr melt, described by a machine-learned potential~\cite{byggmastar_nine-element_2026}, the present workflow gives the complete $8\times8$ Fick matrix. The two melts represent opposite regimes, a strongly non-ideal and a nearly ideal thermodynamic factor, and together they show a case in which the Darken construction of mobility databases fails and one in which it is adequate. Simulations of MEAM CoCrFeMnNi at multiple temperatures connect the two regimes within one potential. Because the matrix factorizes into kinetic and thermodynamic parts, a comparison with a CALPHAD description separates thermodynamic from kinetic differences, and the simulated kinetics can be \textit{combined} with a thermodynamic factor from, e.g., a CALPHAD assessment.

\subsubsection*{RESULTS}\label{sec:results}

\paragraph*{Fick matrices from equilibrium fluctuations}

\begin{figure*}[t]
\centering
\includegraphics[width=\textwidth]{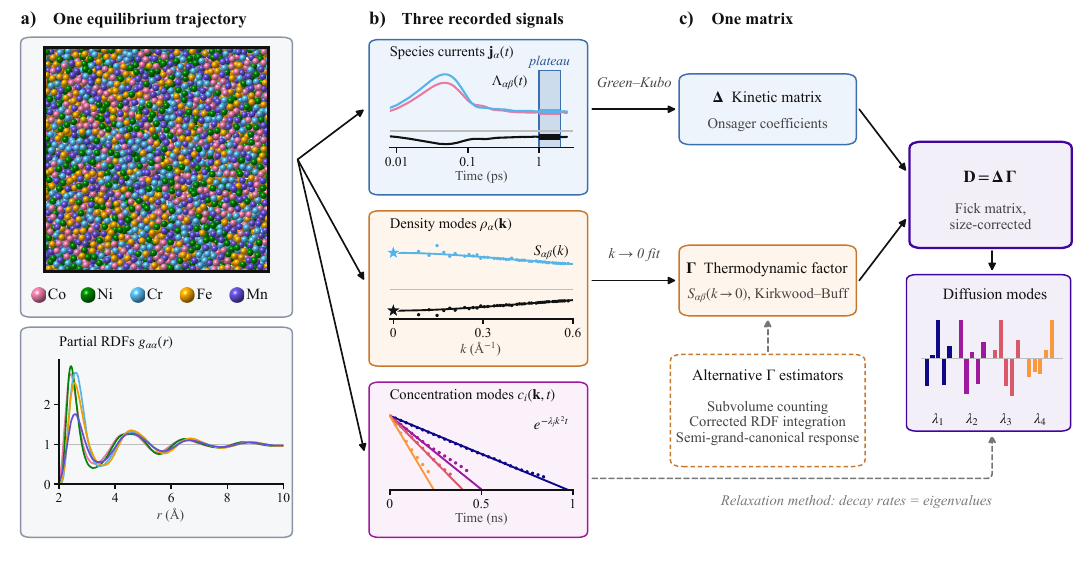}
\caption{\textbf{One set of equilibrium trajectories yields the Fick matrix and its validation.} \textbf{a}, Slab of a 32\,000-atom MEAM CoCrFeMnNi melt at 1607~K and its like-pair radial distribution functions. \textbf{b}, The three recorded signals: running Green--Kubo integrals $\Lambda_{\alpha\beta}(t)$ of the species currents with the plateau window (shaded), partial structure factors $S_{\alpha\beta}(k)$ at small $k$ with the matrix Ornstein--Zernike fit and its $k\to0$ limit (stars), and the decay of the four concentration normal modes at $k = 0.169$~\AA$^{-1}$ with the rates predicted from $\Dm$ (lines). \textbf{c}, The kinetic matrix $\Del$ and the thermodynamic factor $\Gam$ give $\Dm = \Del\Gam$ and its diffusion modes. Dashed paths mark the validation tests, of which only the semi-grand-canonical response requires separate simulations.}
\label{fig:workflow}
\end{figure*}

In the molar (number-fixed) reference frame, the diffusion fluxes of the $N-1$ independent species of an $N$-component liquid are
\begin{equation}
\mathbf{J}_i = -\rho\sum_{j=1}^{N-1} D_{ij}\,\nabla x_j ,
\label{eq:fick}
\end{equation}
where $\mathbf{J}_i$ is the number of atoms of species $i$ crossing unit area per unit time, $\rho$ is the number density, $x_j$ are mole fractions and species $N$ is constrained by $\sum_\alpha x_\alpha = 1$. The Fick matrix factorizes as
\begin{equation}
\Dm = \Del\,\Gam ,\qquad \Gamma_{ij} = x_i\,\frac{\partial \beta\mu_i}{\partial x_j}\Big|_{T,p},
\label{eq:DG}
\end{equation}
into a kinetic matrix $\Del$ and the thermodynamic factor $\Gam$. Here $\beta = 1/k_BT$, $\mu_i$ are chemical potentials, and each derivative is taken with the other independent mole fractions fixed, so that $x_N$ closes the sum (Methods). Both factors can be obtained from the same equilibrium trajectory as illustrated in the workflow overview (Fig.~\ref{fig:workflow}). $\Del$ follows from the Onsager coefficients $\Lambda_{\alpha\beta}$, Green--Kubo integrals of the correlations of the species currents. Their self parts correspond to the tracer diffusivities $D^*_\alpha$, which we obtain separately from the mean-squared displacements, and their distinct parts describe the correlated motion of different atoms. $\Gam$ follows from the long-wavelength limit of the partial structure factors, $S_{\alpha\beta}(k\to0) = \langle\delta N_\alpha\delta N_\beta\rangle/\langle N\rangle$, which measures the composition fluctuations of the liquid, through a Kirkwood--Buff inversion at constant pressure. For an ideal mixture, $\Gam$ reduces to the identity matrix.

Written generally for $N$ components, the two factors are combined into a single matrix product of the Onsager matrix and the inverse of the long-wavelength fluctuation matrix, projected to a constant pressure (Eq.~\eqref{eq:compact} in Methods and Supplementary Note~1). The analysis presented in this work therefore contains no steps or assumptions specific to a particular number of components. Only the size of the matrices grows, from 15 distinct Onsager coefficients and 15 partial structure factors for five components, to 45 of each for nine. Momentum conservation reduces the independent Onsager coefficients to 10 and 36. The factorization additionally makes direct comparison with mobility databases transparent, because they keep a thermodynamic factor of the same form and differ only in $\Del$.

The individual elements of $\Dm$ depend on which species is taken as the dependent one and on the reference frame. Its eigenvalues and eigenvectors do not, provided that the eigenvectors are written as changes of all $N$ mole fractions (Methods). The eigenvectors also have a direct physical meaning. A composition perturbation with the pattern of an eigenvector $\mathbf{v}_j$ evolves as a single diffusion problem with diffusivity $\lambda_j$~\cite{toor_solution_1964,stewart_matrix_1964},
\begin{equation}
\delta\mathbf{x}(\mathbf{k},t) = \sum_j a_j\,\mathbf{v}_j\,e^{-\lambda_j k^2 t},
\label{eq:modes}
\end{equation}
where $k$ is the wavevector of the perturbation. Onsager reciprocity, thermodynamic stability and the non-negative entropy production make the eigenvalues real and non-negative, and they are positive for both melts studied here. The amplitudes $a_j$ are statistically uncorrelated at long wavelengths (Methods). We therefore report and use the diffusion modes $(\lambda_j,\mathbf{v}_j)$ for comparisons. Equation~\eqref{eq:modes} also allows the complete matrix to be validated, because spontaneous long-wavelength composition disturbances in an equilibrium trajectory must decay at the rates $\lambda_j k^2$. We measure these rates directly with the relaxation method (Fig.~\ref{fig:workflow} and Methods).

\paragraph*{Tracer diffusivities hide a fourfold spread of the modes}

\begin{figure*}[t]
\centering
\includegraphics[width=\textwidth]{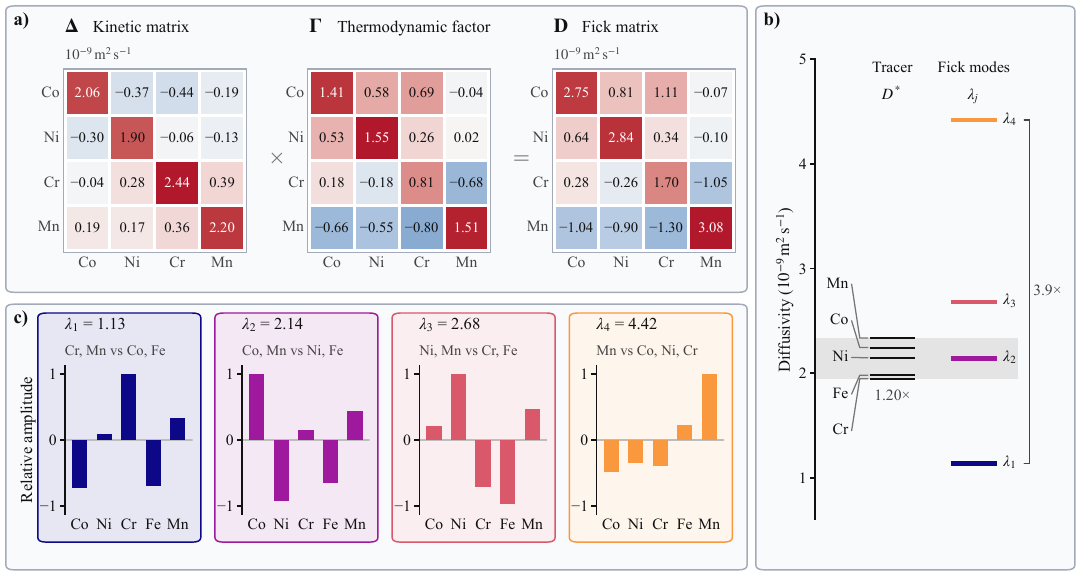}
\caption{\textbf{The diffusion modes of liquid MEAM CoCrFeMnNi span a factor of four, whereas the tracer diffusivities differ by only 20\%.} \textbf{a}, The kinetic matrix $\Del$, the thermodynamic factor $\Gam$ and the Fick matrix $\Dm = \Del\Gam$ at 1607~K (five-replica means, basis Co, Ni, Cr, Mn with Fe dependent). \textbf{b}, Tracer diffusivities $D^*$ (black) and eigenvalues $\lambda_j$ of $\Dm$ (colors), with the range of the tracer values shaded grey. Standard errors are 0.01 (tracers) and 0.01--0.04~\Dunit\ (eigenvalues). \textbf{c}, The four diffusion modes as composition patterns of all five species. Values here and in Table~\ref{tab:modes}, except the Darken ratios of the table, are corrected for finite size, whereas the other figures use the simulated box size (Methods).}
\label{fig:cantor}
\end{figure*}

We simulated the equiatomic CoCrFeMnNi melt with the second-nearest-neighbor modified embedded-atom potential of Choi et al.~\cite{choi_understanding_2018}, which is widely used for this alloy and whose liquidus and solid--liquid partitioning have been determined with hybrid Monte Carlo--molecular dynamics simulations~\cite{copley_overcoming_2025}. Five independent microcanonical trajectories of 5~ns and 32\,000 atoms were generated at 1607~K, close to the CALPHAD (TCHEA8) liquidus of 1595~K, the temperature of earlier \textit{ab initio} simulations of this melt~\cite{ding_melts_2018}, and about 65~K above the liquidus of the potential~\cite{copley_overcoming_2025} (Methods). The resulting matrices are shown in Fig.~\ref{fig:cantor}a. The four finite-size-corrected eigenvalues of $\Dm$ span a factor of 3.9, from 1.13 to 4.42~\Dunit\ (Fig.~\ref{fig:cantor}b). The five tracer diffusivities, obtained from the Einstein relation, Eq.~\eqref{eq:einstein}, differ by only 20\% between the slowest species (Cr) and the fastest (Mn). The tracer diffusivities therefore do not generally bracket the collective rates: the slowest composition pattern relaxes with 0.58 times the tracer diffusivity of the slowest atom, and the fastest with 1.9 times that of the fastest atom. Estimates of solute redistribution based on tracer diffusivities, or on a single average diffusivity, can thus be wrong by nearly a factor of two in either direction.

The off-diagonal elements of $\Dm$ are not small either. The four largest in magnitude, $D_{\mathrm{MnCr}}$, $D_{\mathrm{CoCr}}$, $D_{\mathrm{CrMn}}$ and $D_{\mathrm{MnCo}}$, amount to between a third and two thirds of the diagonal element of the same row, meaning that a gradient of one species drives substantial fluxes of the others. Every off-diagonal element except $D_{\mathrm{NiMn}}$, whose counterpart $\Gamma_{\mathrm{NiMn}}$ is close to zero, has the sign of the corresponding element of $\Gam$. The negative $D_{\mathrm{CrMn}}$, for example, drives Cr towards regions where Mn replaces Fe, in line with the negative $\Gamma_{\mathrm{CrMn}}$, which means that replacing Fe by Mn lowers the chemical potential of Cr. The kinetic matrix encodes the correlated motion of different atoms. The distinct parts of the like-species Onsager coefficients are negative for every species, between 4\% (Cr) and 30\% (Mn) of the self part, and all unlike-species coefficients are negative. Most of this is required by momentum conservation. In a box of fixed total momentum, the mass-weighted distinct correlations cancel the positive self part in every column of $\Lam$, and correlations of this kind alone, which leave the kinetic matrix at its Darken form, amount to 15--23\% of the self parts (Methods). The correlations beyond the Darken form are smaller and of both signs, from $+11\%$ of the self part for Cr to $-9\%$ for Mn.

\begin{table*}[t]
\caption{\textbf{Diffusion modes of liquid MEAM CoCrFeMnNi at 1607~K.} Composition patterns (eigenvectors of $\Dm$, normalized to the largest component), eigenvalues $\lambda_j$ (five-replica means with the standard error of the last digit in parentheses), eigenvalues $\gamma_j$ of the matching eigenvectors of $\Gam$, and the ratio to the generalized-Darken eigenvalue at the simulated box size.}
\label{tab:modes}
\begin{tabular*}{\textwidth}{@{\extracolsep{\fill}}lrrrrrccc@{}}
\toprule
Mode & Co & Ni & Cr & Fe & Mn & $\lambda_j$ ($10^{-9}$\,m$^{2}$\,s$^{-1}$) & $\gamma_j$ & $\lambda_j/\lambda_j^{\mathrm{Darken}}$ \\
\midrule
1 (slowest) & $-0.72$ & $+0.09$ & $+1.00$ & $-0.70$ & $+0.33$ & 1.13(1) & 0.42 & 1.29 \\
2           & $+1.00$ & $-0.93$ & $+0.16$ & $-0.66$ & $+0.43$ & 2.14(3) & 0.95 & 1.04 \\
3           & $+0.21$ & $+1.00$ & $-0.71$ & $-0.97$ & $+0.47$ & 2.68(3) & 1.45 & 0.90 \\
4 (fastest) & $-0.48$ & $-0.35$ & $-0.40$ & $+0.23$ & $+1.00$ & 4.42(4) & 2.45 & 0.82 \\
\botrule
\end{tabular*}
\end{table*}

The computed modes are listed in Table~\ref{tab:modes} and visualized in Fig.~\ref{fig:cantor}c. The slowest mode enriches Cr and, to a lesser extent, Mn at the expense of Co and Fe. The fastest mode on the other hand moves Mn, together with a small share of Fe, against Co, Ni and Cr. Any composition disturbance in this melt, for example the solute pile-up ahead of a solidification front, is a superposition of these four patterns and relaxes with four time constants that differ by a factor of four.

\paragraph*{Four estimators agree on the thermodynamic factor}

As shown below, the spread of the modes, and the slow mode in particular, follows the eigenvalues of the thermodynamic factor. Its calculation from the equilibrium trajectory is also the step most prone to a silent failure. We therefore tested it against three alternative estimators, one of which measures a response rather than fluctuations, and validated the complete matrix against directly measured relaxation rates. Kirkwood--Buff integrals~\cite{kirkwood_statistical_1951} are commonly obtained by integrating radial distribution functions, or by counting particles in subvolumes, with corrections for the finite box, the closed ensemble and the truncation of the integrals~\cite{kruger_kirkwoodbuff_2013,ganguly_convergence_2013,milzetti_convergence_2018,dawass_finite-size_2018,simon_kirkwoodbuff_2022}. These integrals are dominated by the tails of the radial distribution functions, where a normalization offset of order $1/N_{\mathrm{at}}$, with $N_{\mathrm{at}}$ the number of atoms in the box, integrated over the box volume, shifts the elements of $\mathbf{S}(0)$ by as much as their deviations from the ideal mixture. For the trajectories used here, integrals evaluated without these corrections give an $\mathbf{S}(0)$ that is not positive definite (Supplementary Note~2).

\begin{figure*}[t]
\centering
\includegraphics[width=\textwidth]{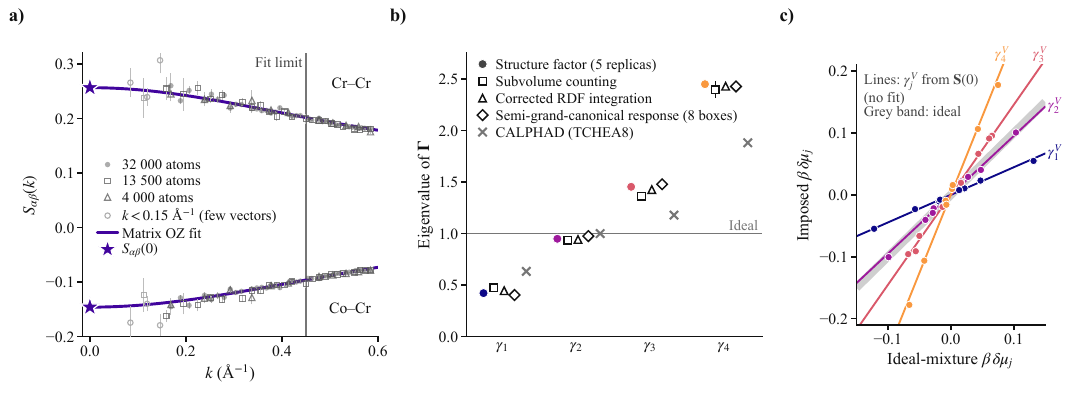}
\caption{\textbf{Four estimators agree on the thermodynamic factor.} \textbf{a}, Partial structure factors $S_{\mathrm{CrCr}}(k)$ and $S_{\mathrm{CoCr}}(k)$ at small $k$ for boxes of 32\,000, 13\,500 and 4\,000 atoms, with the matrix Ornstein--Zernike fit to the 32\,000-atom data (line, dashed beyond the fit range) and its $k\to0$ limit (stars). Error bars are standard errors from time blocks. Grey symbols mark shells with few wavevectors, which carry little weight in the fit. \textbf{b}, Eigenvalues of $\Gam$ from the structure factors (colored, standard errors smaller than the symbols) and from the three alternative estimators (jackknife errors for subvolume counting). Subvolume counting and the integration of the radial distribution functions use one replica, whose own structure-factor eigenvalues lie up to 5\% above the five-replica means shown here. The response estimate is converted from fixed volume to constant pressure with a term from the structure factors. The line marks the ideal mixture. \textbf{c}, Semi-grand-canonical response along each eigenmode of the fixed-volume thermodynamic factor $\Gam^{V}$, given as the imposed $\beta\,\delta\mu_j$ against the value $\beta\,\delta\mu_j^{\mathrm{id}}$ that an ideal mixture would need for the measured composition change. Lines have the slopes $\gamma^{V}_j$ predicted from the structure factors, with no adjustable parameter, and the grey band marks the ideal mixture.}
\label{fig:thermo}
\end{figure*}

Reciprocal-space methods, by contrast, use the entire periodic box, thus avoiding the truncation of real-space integrals and subvolumes, and have been shown to give more reliable and numerically more stable estimates~\cite{nichols_improved_2009,busselez_robust_2025}. We therefore compute the partial structure factors directly at the wavevectors allowed by the periodic box and extrapolate them to $k=0$ using a matrix Ornstein--Zernike form~\cite{savoj_chemical_2026} (Fig.~\ref{fig:thermo}a and Methods), and use the real-space methods as alternative estimators. Self-validation tests applied to the result are collected in Supplementary Table~10. Only one of these tests is a strict physical requirement: thermodynamic stability requires $\mathbf{S}(0)$, and with it the Gibbs-energy Hessian, to be positive definite, and both are. The others compare alternative analysis choices and simulation conditions against practical tolerances chosen for this work. The number--number structure factor obtained from the matrix fit, for example, coincides with the extrapolation of the directly measured $S_{NN}(k)$ on its own (Supplementary Note~2). The eigenvalues of $\Gam$, between 0.42 and 2.45 (Table~\ref{tab:modes}), show that the melt is strongly and anisotropically non-ideal. They, and the resulting Fick eigenvalues, change by no more than about 2\% with the box size or the range of the fit.

The three alternative estimators, two real-space methods and a response measurement, confirm $\Gam$ (Fig.~\ref{fig:thermo}b). Both real-space methods were applied to one replica and are compared with the structure-factor eigenvalues of the same replica. Counting species in randomly placed cubes and extrapolating to infinite size~\cite{schnell_thermodynamics_2011,cortes-huerto_communication_2016} gives eigenvalues within 8\% of these, and integrating the radial distribution functions with the closed-ensemble and finite-volume corrections applied consistently (Methods) gives eigenvalues within 4\%. The third method measures the response directly using semi-grand-canonical simulations, where species are exchanged at imposed chemical-potential differences. In eight such boxes of fixed volume, the structure factors predict without adjustable parameters that the chemical-potential difference imposed along each mode of the fixed-volume thermodynamic factor $\Gam^{V}$ is $\gamma^{V}_j$ times the value that an ideal mixture would need for the measured composition change (Fig.~\ref{fig:thermo}c). The slopes fitted to the boxes are 0.98, 1.03, 1.01 and 0.99 times these predictions, whereas the softest and stiffest modes depart clearly from the ideal mixture. This comparison is made at fixed volume, before any conversion to constant pressure. The Hessian fitted to these boxes reproduces in particular the excess couplings of Cr to Co and Mn, which have the opposite sign in the CALPHAD description, and, after conversion to constant pressure with a term from the structure factors, gives eigenvalues of $\Gam$ within 5\% (Supplementary Note~3). The CALPHAD description is significantly less anisotropic (Fig.~\ref{fig:thermo}b). Measured by the free-energy curvature for exchanging one species for another relative to the ideal mixture (Methods), exchanging Co and Cr is softer than ideal in the simulation (0.67) but stiffer in CALPHAD (1.36), and exchanging Cr and Mn the reverse (1.90 against 0.91). Cr and Fe also lie on opposite sides of the ideal value (0.88 against 1.11), and Cr and Ni marginally so (1.14 against 0.98), whereas the six pairs without Cr differ in degree but not in direction.

The kinetic matrix is validated differently. Unlike the thermodynamic factor, it has no direct alternative estimator that does not rest on the same current correlations. The Einstein form of the Onsager coefficients, for example, is formally equivalent to the evaluation of the Green--Kubo integrals. We therefore test its sensitivity to the analysis and to the simulation conditions here, and validate it, together with $\Gam$, with the relaxation method in the next section. Halving or shifting the window in which the Green--Kubo integrals are read changes the Fick eigenvalues by at most 0.4\%. A canonical trajectory with a Nos\'e--Hoover thermostat reproduces the eigenvalues of the microcanonical replicas within 2.4\% (Supplementary Table~10), consistent with the expectation that such a thermostat leaves transport coefficients unchanged at the coupling used~\cite{maginn_best_2019}. The finite-size correction is validated using a separately simulated size series. The shear viscosity of the same model and box size gives a Yeh--Hummer shift~\cite{yeh_system-size_2004,jamali_generalized_2020} of 5\% of the slowest eigenvalue, and with this shift the eigenvalues obtained in boxes of 4\,000 and 13\,500 atoms agree with those of the 32\,000-atom boxes to within 1.4\%.

\paragraph*{Concentration fluctuations relax at the predicted rates}

\begin{figure*}[t]
\centering
\includegraphics[width=\textwidth]{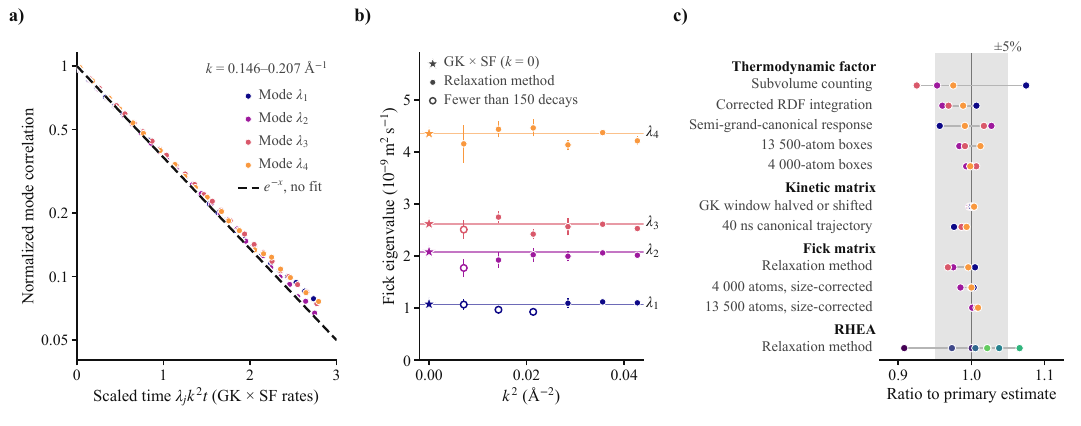}
\caption{\textbf{The relaxation rates measured in equilibrium agree with the matrix.} \textbf{a}, Normalized correlation functions of the four concentration normal modes at the four well-sampled wavevectors ($k = 0.146$--$0.207$~\AA$^{-1}$) against time scaled with the eigenvalues of the Green--Kubo\,$\times$\,structure-factor (GK\,$\times$\,SF) matrix, $\lambda_j k^2 t$. The dashed line is $e^{-x}$, without a fit. \textbf{b}, Fick eigenvalues from the relaxation method versus $k^2$ (open: fewer than 150 decays), with the GK\,$\times$\,SF eigenvalues (stars and lines at $k=0$). Error bars are standard errors over trajectories. \textbf{c}, Validation tests as ratios to the primary GK\,$\times$\,SF estimate of each melt (Supplementary Table~10). The real-space estimators of $\Gam$ are compared with the structure-factor values of the replica they use. Dots show individual modes from the slowest to the fastest, bars span their range, and the shaded band marks $\pm5\%$.}
\label{fig:relax}
\end{figure*}

According to Eq.~\eqref{eq:modes}, long-wavelength composition disturbances in the equilibrium liquid decay at the rates $\lambda_j k^2$, which validates the product $\Del\Gam$ as a whole. The relaxation method measures these rates directly (Methods), and is the simulation analog of dynamic light scattering, which measures the eigenvalues of the Fick matrix from the decay of concentration fluctuations and has been applied to ternary liquids~\cite{mountain_light_1969,ivanov_measurement_2008,bardow_interpretation_2007,heller_diffusivities_2016,koller_dynamic_2024}. The method computes the correlation matrix of the concentration modes, $\mathbf{F}(k,t)$, at the smallest wavevectors of the box and extracts its normal modes and decay rates, without Green--Kubo integrals, structure-factor fits or a Kirkwood--Buff inversion. When time is scaled with the eigenvalues of $\Dm$, the decays of all four modes at all well-sampled wavevectors collapse onto a single exponential over more than a decade (Fig.~\ref{fig:relax}a), with no adjustable parameters. The directly measured eigenvalues show no resolvable dependence on $k$ (Fig.~\ref{fig:relax}b) and agree with those of $\Dm$ to within 3.2\% for every mode, and the normal modes have the same composition patterns as the eigenvectors of $\Dm$. The same correlation matrix also yields the complete matrices. Its matrix logarithm gives $\Dm(k)$, and its equal-time value gives the Gibbs-energy Hessian and hence $\Gam$. Their elements agree closely with the Green--Kubo\,$\times$\,structure-factor matrices, and the molar-frame Onsager matrix $\Dm\Hm^{-1}$ obtained in this way agrees with the one computed from the Green--Kubo coefficients to within 0.01~\Dunit\ (Supplementary Note~5). This includes the elements $D_{\mathrm{CoCr}}$ and $D_{\mathrm{MnCr}}$, which set the cross-diffusion discussed below, and each replica on its own gives the same signs of the resulting fluxes. The relaxation method uses the same trajectories but none of the processing steps of the primary estimate. It therefore estimates the Fick matrix and both of its factors by a separate analysis, although not from separate samples. Because a mode at wavevector $k$ relaxes within $1/(\lambda_j k^2)$, up to a nanosecond at the smallest wavevectors, a trajectory contains few independent decays, and we use the relaxation method for validation rather than as the primary estimator.

Figure~\ref{fig:relax}c summarizes the validation tests described above as ratios to the primary estimate, the Green--Kubo\,$\times$\,structure-factor matrix of the five 32\,000-atom microcanonical replicas, or for RHEA of its five 54\,000-atom trajectories. For MEAM CoCrFeMnNi every ratio lies within 8\%, and every comparison of Fick eigenvalues within 3.2\%.

\paragraph*{Correlated motion compresses the diffusion spectrum}

\begin{figure*}[t]
\centering
\includegraphics[width=\textwidth]{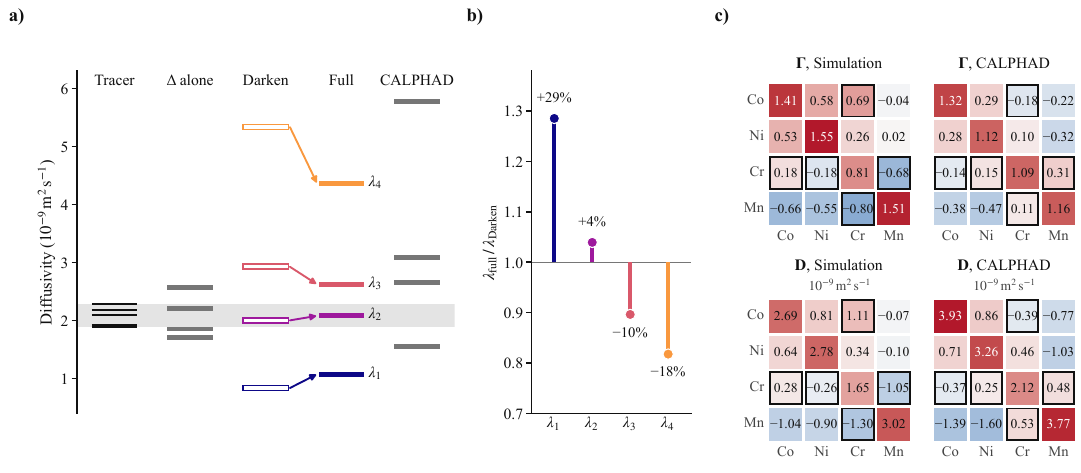}
\caption{\textbf{Correlated motion compresses the spectrum, and CALPHAD reverses the couplings of Cr.} \textbf{a}, Tracer diffusivities of MEAM CoCrFeMnNi and eigenvalues of the kinetic matrix alone (ideal thermodynamics), of the generalized Darken approximation (outlined), of the full matrix (filled) and of the CALPHAD description (MOBHEA3 mobilities, TCHEA8 thermodynamics). Arrows connect the Darken and full eigenvalues of each mode, and the grey band marks the range of the tracer values. \textbf{b}, Ratio of the full to the Darken eigenvalue for each mode. \textbf{c}, $\Gam$ (top) and $\Dm$ (bottom) from the simulation and from CALPHAD, each pair on a common color scale. Boxes mark off-diagonal elements that have opposite signs in the two descriptions and magnitudes above 0.1 in both.}
\label{fig:beyond}
\end{figure*}

For uncorrelated velocities of different atom types, the kinetic matrix follows from the tracer diffusivities alone, in the generalized Darken form~\cite{krishna_darken_2005,liu_predictive_2011}
\begin{equation}
\Delta^{\mathrm{D}}_{ij} = \delta_{ij}D^*_i - x_i\,\big(D^*_j - D^*_N\big),
\label{eq:darken}
\end{equation}
which follows from Eq.~\eqref{eq:delta} when all distinct velocity correlations vanish (Methods). This construction is commonly used by diffusion-mobility databases. The kinetic matrix implied by the MOBHEA3 and TCHEA8 description of this melt, for example, equals the Darken form of the database's own tracer diffusivities to numerical precision. The simulated kinetic matrix, in contrast, deviates by up to 0.39~\Dunit\ in individual elements even from the closest Darken form, obtained by a least-squares fit of the five diffusivities. At equiatomic composition, Eq.~\eqref{eq:darken} makes all off-diagonal elements of a column equal, whatever the tracer diffusivities. In the simulated kinetic matrix they differ even in sign, for example $-0.38$, $-0.05$ and $+0.33$~\Dunit\ in the Cr column at the simulated box size (Supplementary Table~5). This deviation matters, as illustrated in Fig.~\ref{fig:beyond}a,b. With the simulated tracer diffusivities and $\Gam$, the full matrix places the slowest eigenvalue 29\% above its Darken counterpart and the fastest 18\% below it (Fig.~\ref{fig:beyond}b). The Darken approximation thus widens the spread of the spectrum from 4.0 to 6.4. These comparisons are made at the simulated box size, at which both matrices describe the same simulated dynamics, hence the spread of 4.0 rather than the 3.9 of the size-corrected matrix. The finite-size correction has no unique counterpart for the Darken matrix, but correcting both, either by adding the same term to every eigenvalue or by building the Darken matrix from the corrected tracer diffusivities, changes the ratios of the extreme modes by at most 0.03. In this melt, correlated atomic motion therefore compresses the spectrum by speeding up the composition pattern that the thermodynamics opposes least and slowing down the one it opposes most. Because $\Dm$ and $\Gam$ have nearly the same eigenvectors (angles of 1--7$^\circ$ between the five-species patterns) and the eigenvalues of $\Del$ alone span only a factor of 1.5, the spread of the modes originates in the thermodynamic factor and is moderated by the kinetics.

The CALPHAD description gives a spectrum of similar width, 3.7, for different reasons (Fig.~\ref{fig:beyond}a,c). Its thermodynamic factor is less anisotropic, with most couplings of Cr to the other species of opposite sign, its tracer diffusivities are a third to almost a half higher than the simulated ones for all species except Cr, and its kinetics contains no correlated motion. The Fick matrices inherit the difference in sign (Fig.~\ref{fig:beyond}c). Five of their twelve off-diagonal elements, all of which involve Cr, have opposite signs. The largest, $D_{\mathrm{MnCr}}$, is $-1.30$~\Dunit\ in the simulation and $+0.53$~\Dunit\ in the CALPHAD description.

\paragraph*{The thermodynamic factor sets the sign of cross-diffusion}

\begin{figure}[t]
\centering
\includegraphics[width=\columnwidth]{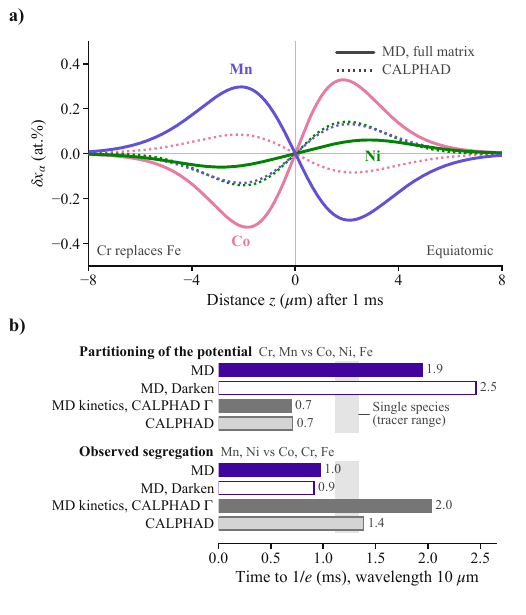}
\caption{\textbf{The thermodynamic factor sets the direction of cross-diffusion and which pattern relaxes slowly.} \textbf{a}, Profiles of Co, Ni and Mn after 1~ms in a diffusion couple in which Cr replaces 5~at.\% of Fe on the left of an equiatomic melt, from the simulated matrix (solid) and the CALPHAD description (dotted). The three species have no initial difference. \textbf{b}, Time in which the norm of a sinusoidal disturbance of wavelength 10~$\mu$m, taken over all five species, first falls to $1/e$ of its initial value, for the two composition patterns and the four matrices labeled on the left. The band shows single-species decay over the range of the tracer diffusivities. Both panels are linear solutions with constant matrices (Methods).}
\label{fig:couple}
\end{figure}

A similar spectral width does not imply a similar flux response. Figure~\ref{fig:couple} shows two linear solutions of the multicomponent diffusion equation with constant matrices (Methods). In the first, a diffusion couple, Cr replaces 5~at.\% of Fe on one side of an equiatomic melt. Co, Ni and Mn have no initial gradient, yet the cross terms move them (Fig.~\ref{fig:couple}a). With the simulated matrix, Mn is drawn into the Cr-rich side and Co is pushed out of it, each by about 0.3~at.\%, so that between the two extrema of their profiles both diffuse against their own concentration gradients. The profiles keep this amplitude and widen as $\sqrt{t}$. The CALPHAD description predicts the opposite sign for both elements, following the signs of $D_{\mathrm{CoCr}}$ and $D_{\mathrm{MnCr}}$ (Fig.~\ref{fig:beyond}c). The Darken approximation gives the same signs as the full matrix, with somewhat larger amplitudes. The direction of these fluxes is therefore set by the thermodynamic factor: combining the tracer diffusivities of either description with the simulated $\Gam$ gives the simulated signs, and combining them with the CALPHAD $\Gam$ gives the CALPHAD signs. A single liquid diffusion couple of this kind would therefore discriminate between the two thermodynamic factors.

The second example compares two composition disturbances of a homogeneous liquid: the solid--liquid partitioning reported for this potential, Cr and Mn exchanged against Co, Ni and Fe~\cite{copley_overcoming_2025}, and the segregation observed in cast CoCrFeMnNi, Mn and Ni against Co, Cr and Fe~\cite{laurent-brocq_insights_2015}. Figure~\ref{fig:couple}b gives the time in which each falls to $1/e$ at a wavelength of 10~$\mu$m, within the range of dendrite arm spacings in solidified alloys~\cite{dantzig_solidification_2009}. With the simulated matrix, the potential's pattern relaxes in 1.9~ms, twice as slowly as the observed one (1.0~ms), whereas with the CALPHAD description the order is reversed (0.7 and 1.4~ms). Exchanging only the thermodynamic factor exchanges the order: the simulated kinetic matrix combined with the CALPHAD $\Gam$ relaxes the potential's pattern in 0.7~ms and the observed one in 2.0~ms. Which pattern is slow is therefore set by $\Gam$, whose softest direction is close to the slowest diffusion mode in either description. Correlated atomic motion, the difference between the full and the Darken matrices, changes these times by 6--21\%. Because every rate scales with $k^2$, these ratios hold at any wavelength.

\paragraph*{Darken holds in a nearly ideal nine-component melt}

\begin{figure*}[t]
\centering
\includegraphics[width=\textwidth]{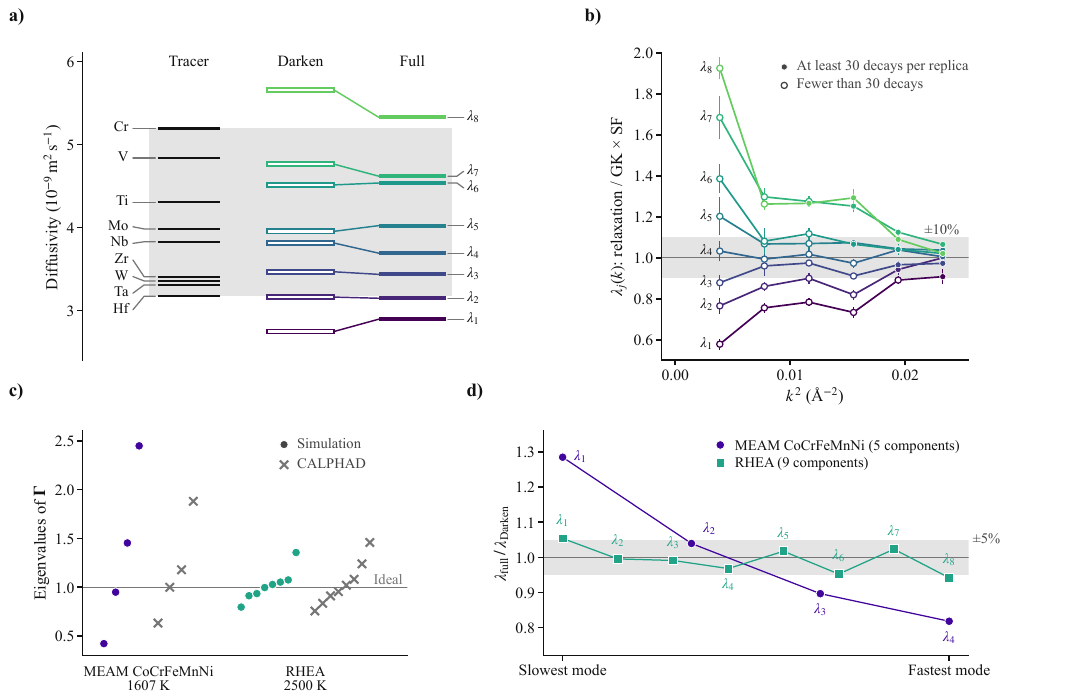}
\caption{\textbf{The Darken approximation holds in a nine-component melt with weak correlations and nearly ideal thermodynamics.} \textbf{a}, RHEA (equiatomic CrHfMoNbTaTiVWZr) at 2500~K and the simulated box size: tracer diffusivities of the nine species and the eight eigenvalues of the generalized Darken (outlined) and full (filled) matrices, with the range of the tracer values shaded grey. \textbf{b}, Eigenvalues from the relaxation method divided by the Green--Kubo\,$\times$\,structure-factor values, versus $k^2$ (open: fewer than 30 decays per replica). The band marks $\pm10\%$. \textbf{c}, Eigenvalues of $\Gam$ for MEAM CoCrFeMnNi (1607~K) and RHEA (2500~K) from the simulations (dots) and from CALPHAD (crosses). The line marks the ideal mixture. \textbf{d}, Ratio of the full to the Darken eigenvalue for each mode of both melts, from the slowest to the fastest, with a band of $\pm5\%$.}
\label{fig:rhea}
\end{figure*}

The presented workflow contains no limitations or assumptions specific to $N=5$. To test it at larger $N$, we applied it unchanged to an equiatomic nine-component refractory high-entropy alloy (RHEA) CrHfMoNbTaTiVWZr at 2500~K, about 100~K above its CALPHAD liquidus (2405~K with TCHEA8) and well above the melting range of the potential (Methods),
using a tabulated Gaussian-approximation potential~\cite{byggmastar_nine-element_2026,byggmastar_simple_2022}. These simulations used 54\,000 atoms, five trajectories of 5~ns, 45 Onsager coefficients and 45 partial structure factors (Methods). The eight eigenvalues of the Fick matrix lie between 2.9 and 5.3~\Dunit\ at the simulated box size (Fig.~\ref{fig:rhea}a), with standard errors of about 1\%, and between 3.0 and 5.4~\Dunit\ after the finite-size correction, which for this melt is estimated with the expression validated for MEAM CoCrFeMnNi. The alternative estimators of $\Gam$ and the size series were computed for MEAM CoCrFeMnNi, which serves as the benchmark. For RHEA, the stability, fit-range and Green--Kubo window tests and the relaxation method are used (Supplementary Table~10). The relaxation method is consistent with these results. The directly measured eigenvalues converge to the Green--Kubo\,$\times$\,structure-factor values as the number of sampled decays grows and agree to within 9\% at the best-sampled wavevector. At the smallest wavevectors, which are sampled by few decays, the measured spectrum is spread outwards (Fig.~\ref{fig:rhea}b), the bias expected for the eigenvalues of a matrix estimated from few independent realizations.

The RHEA melt illustrates an opposite case to MEAM CoCrFeMnNi (Fig.~\ref{fig:rhea}c,d). Its thermodynamic factor is close to ideal, with eigenvalues between 0.80 and 1.36, in good agreement with the CALPHAD description. Part of this contrast is due to the higher temperature. At 2500~K, however, the eigenvalues of $\Gam$ of MEAM CoCrFeMnNi still lie between 0.67 and 1.93 (next section), so that the rest reflects weaker chemical interactions in RHEA. The spread of the modes, 1.8, is therefore set by the kinetics. The tracer diffusivities themselves differ by a factor of 1.6, from the slowest species (Hf) to the fastest (Cr), and the Darken approximation reproduces every eigenvalue to within 6\% and the matrix as a whole to about 10\% (Supplementary Note~6). Correlated motion shifts the extreme modes in the same direction as in MEAM CoCrFeMnNi, but only weakly (Fig.~\ref{fig:rhea}d). Each mode is dominated by one or two species: the slowest exchanges Zr and Hf against Ta and W, and the fastest exchanges Cr against V, the two fastest tracers. At this state point, a mobility database with assessed mobilities would therefore describe the melt to about this accuracy. The database used here, however, assigns the same default value to six of the nine elements (Methods), meaning that the simulation provides a complete kinetic description of this melt where a database relies on default values.

\paragraph*{Heating weakens the correlated motion along the slowest mode}

\begin{figure*}[t]
\centering
\includegraphics[width=\textwidth]{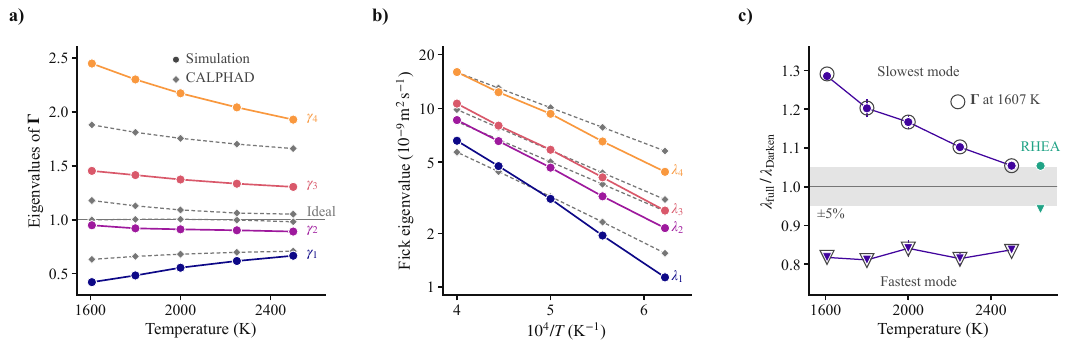}
\caption{\textbf{On heating, the Darken error of the slowest mode of MEAM CoCrFeMnNi falls with its kinetics.} \textbf{a}, Eigenvalues of $\Gam$ between 1607 and 2500~K from the simulations (circles) and from CALPHAD (TCHEA8, diamonds). The line marks the ideal mixture. \textbf{b}, Finite-size-corrected Fick eigenvalues against inverse temperature from the simulations and from CALPHAD (TCHEA8 and MOBHEA3). \textbf{c}, Ratio of the full to the Darken eigenvalue at the simulated box size for the slowest (circles) and the fastest (triangles) mode of MEAM CoCrFeMnNi against temperature, and for RHEA at 2500~K (right edge). Open rings combine the kinetic matrix and the tracer diffusivities of each temperature with $\Gam$ of 1607~K. Error bars are standard errors over three trajectories, and the band marks $\pm5\%$. The values at 1607~K are those of Table~\ref{tab:modes}.}
\label{fig:temp}
\end{figure*}

The two melts differ in chemistry, in temperature and in the interatomic model. To separate the effect of temperature, we simulated MEAM CoCrFeMnNi also at 1800, 2000, 2250 and 2500~K, with three trajectories of 5~ns and 32\,000 atoms at each temperature (Methods and Supplementary Note~8). The thermodynamic factor approaches the ideal mixture with the increase of temperature. Its smallest eigenvalue rises from 0.42 at 1607~K to 0.67 at 2500~K, and its largest falls from 2.45 to 1.93 (Fig.~\ref{fig:temp}a). The composition patterns of the four modes do not change, with overlaps of at least 0.986 with those at 1607~K. The spread of the Fick eigenvalues narrows accordingly, from 3.9 to 2.4 (Fig.~\ref{fig:temp}b). The slowest mode has the largest apparent activation energy, 0.69~eV against 0.50--0.54~eV for the other modes and 0.57--0.59~eV for the tracer diffusivities. Holding either factor at its 1607~K value separates the two contributions. The rise of the smallest eigenvalue of $\Gam$ adds 0.18~eV, and the kinetics along the slowest mode contribute 0.51~eV. A typical Arrhenius extrapolation of tracer diffusivities therefore misjudges the slowest mode also in its temperature dependence.

The Darken error of the slowest mode falls on heating (Fig.~\ref{fig:temp}c). The ratio of the full to the Darken eigenvalue drops from 1.29 at 1607~K to 1.05 at 2500~K, the value also found for the RHEA. This decrease comes from the kinetics. Combining the kinetic matrix and the tracer diffusivities of each temperature with $\Gam$ of any other temperature changes the ratio by less than 0.01 (open rings in Fig.~\ref{fig:temp}c). The thermodynamic factor instead selects the composition direction of the slowest mode, the Cr-rich direction at every temperature, and the size of the error depends on this direction. At 1607~K, an ideal $\Gam$ would give a ratio of 0.90 for the slowest mode. With the CALPHAD $\Gam$, the four ratios are 0.91, 1.02, 1.08 and 0.98, so that the Darken error stays within 9\%, while the modes still span a factor of 3.4. Along the direction selected by the simulated $\Gam$, the correlated motion beyond the Darken form weakens on heating, so that the kinetics of the slowest mode have a lower activation energy (0.51~eV) than the tracer diffusivities (0.58~eV). The fastest mode behaves differently. Its ratio lies between 0.81 and 0.84 at every temperature and remains below that of RHEA (0.94), consistent with the stronger velocity correlations beyond the Darken form in this melt (Discussion). Heating also brings the simulated and the CALPHAD eigenvalues together, because the CALPHAD thermodynamic factor changes little, with its smallest eigenvalue rising only from 0.63 to 0.71. The simulated Fick eigenvalues are 0.73--0.87 times the CALPHAD values at 1607~K, 0.92--1.07 times at 2000 and 2250~K, and 1.00--1.16 times at 2500~K. The slowest composition patterns of the two descriptions, however, remain different at every temperature, with overlaps of at most 0.35.

\subsubsection*{DISCUSSION}\label{sec:discussion}

The complete matrices of the two melts lead to three conclusions. First, tracer diffusivities do not reveal the collective diffusion rates. The diffusion modes of MEAM CoCrFeMnNi span a factor of 3.9 whereas its tracer diffusivities span 1.2, and the CALPHAD description shows a similar contrast (3.7 against 1.8). Second, the thermodynamic factor sets the sign of cross-diffusion and which composition pattern relaxes slowly. Exchanging only the thermodynamic factor, $\Gam$, between the simulated and the CALPHAD descriptions exchanges both (Fig.~\ref{fig:couple} and Supplementary Table~9). Third, the two melts bracket what a diffusion-mobility database can represent. When the thermodynamic factor is strongly non-ideal, as in MEAM CoCrFeMnNi, correlated atomic motion compensates for part of the thermodynamic anisotropy, and the Darken construction misplaces the extreme modes. No choice of atomic mobilities reproduces the simulated kinetic matrix at fixed thermodynamics, because the Darken matrix is a diagonal matrix plus a term of rank one, and the error lies in this structure rather than in the mobilities. Fitted freely, the five mobilities still miss the eigenvalues by 7--9\% and require a Mn mobility of less than half its tracer diffusivity (Supplementary Note~6). In CrHfMoNbTaTiVWZr RHEA, the correlations beyond the Darken form are about three times weaker, 5\% against 16\% of the self parts of the Onsager matrix $\Lam$, and its nearly ideal thermodynamic factor does not amplify them, so that the spectrum is set by the atomic mobilities and the Darken construction is adequate. In MEAM CoCrFeMnNi, the anisotropic $\Gam$ enlarges their effect on the extreme modes from at most 15\% on the eigenvalues of the kinetic matrix $\Del$ alone to 29\% on those of the Fick matrix $\Dm$ (Supplementary Note~6). With the CALPHAD $\Gam$, the same kinetics give errors of at most 9\%, so that the size of the Darken error in the real alloy depends on which thermodynamic factor is correct, whereas the wide spread of the modes appears with either. Two melts do not establish a general rule, but they show that both regimes occur in alloy melts, and the temperature series of MEAM CoCrFeMnNi connects them within one potential. On heating, the Darken error of the slowest mode falls from 29\% to 5\%, the value of RHEA, whereas that of the fastest mode stays between 16 and 19\% (Fig.~\ref{fig:temp}c). The thermodynamic factor selects the direction of the slowest mode, and the correlated motion along that direction, which weakens on heating, sets the size of its error.

Equilibrium MD supplies both the mobilities and their correlations, and matrices such as those reported here can serve as input, for example, to phase-field models of solidification, in which the cross terms of the liquid diffusion matrix affect interface kinetics, partitioning and the stability of the solidification front~\cite{wang_computational_2024,lahiri_theoretical_2017}. Because the two factors are obtained separately, the simulations can also inform mobility assessments. The kinetic matrix and the mode-wise ratios of Fig.~\ref{fig:beyond}b quantify the correction that a Darken-type mobility model would need, and the thermodynamic factor can be compared with the CALPHAD description of the liquid, as the reversed signs of the Cr couplings show.

Three elements extend the approach of earlier studies of molecular mixtures, which used Kirkwood--Buff integrals from radial distribution functions~\cite{liu_fick_2011,liu_fick_2012,guevara-carrion_fick_2020,fingerhut_thermodynamic_2020}, to many-component melts. The thermodynamic factor is taken from the small-wavevector limit of the partial structure factors, which avoids integrating noisy radial distribution functions over their tails. The number of components enters only through the size of the matrices, so that the same analysis gave the $4\times4$ and the $8\times8$ matrix. Finally, the thermodynamic factor is tested against alternative estimators, and the measured relaxation rates validate the complete matrix against the physical process that it describes. For metallic melts, where light-scattering measurements of this relaxation are not available, the simulation provides the relaxation spectrum directly.

Based on these tests (Supplementary Table~10), we suggest a practical validation sequence for multicomponent Fick matrices from equilibrium MD. It consists of (i) positive definiteness of $\mathbf{S}(0)$, the only strict thermodynamic requirement and a cheap test that already identifies uncorrected Kirkwood--Buff integrals; (ii) stability of the $k\to0$ extrapolation against the fit range; (iii) agreement with at least one alternative estimator of $\Gam$; (iv) a Green--Kubo plateau that does not depend on the integration window; (v) a finite-size correction based on the viscosity of the same model; and (vi) the measured relaxation rates, which test the eigenvalues directly from the stored positions without additional simulations.

The comparison with CALPHAD also shows how the factorization locates the errors of an interatomic model. Every pair exchange for which the two thermodynamic factors lie on opposite sides of the ideal mixture involves Cr (Co--Cr, Cr--Fe, Cr--Mn and Ni--Cr). The liquid mixing enthalpies of the binaries locate the error in two Cr interactions. The potential gives $+10$~kJ\,mol$^{-1}$ for Co--Cr and $+7$~kJ\,mol$^{-1}$ for Cr--Fe, whereas the assessed CALPHAD liquid gives $-1$ and $-4$~kJ\,mol$^{-1}$, consistent with calorimetry of liquid Fe--Cr~\cite{thiedemann_mixing_1998} and with the signs of semi-empirical estimates~\cite{takeuchi_classification_2005}. The Cr--Mn and Ni--Cr binaries agree with the assessment to within 1.4~kJ\,mol$^{-1}$, so their reversed exchanges in the five-component melt follow from the Cr interactions with Co and Fe (Methods). In each description the slowest mode follows the soft direction of the Gibbs-energy Hessian, the liquid part of the driving force for solid--liquid partitioning. The potential partitions Cr and Mn into the liquid~\cite{copley_overcoming_2025}, whereas cast alloys show Mn and Ni enriched between the dendrites~\cite{laurent-brocq_insights_2015}, close to the soft direction of the CALPHAD description. The MEAM CoCrFeMnNi matrix reported here is therefore that of the potential, whose Cr interactions limit the transfer to the real alloy. Heating does not remove this limitation. The simulated and the CALPHAD eigenvalues converge above 2000~K, but the slowest composition patterns remain different (Fig.~\ref{fig:temp}). The factorization offers a practical way around this limitation, combining the simulated kinetic matrix, correlations included, with an assessed thermodynamic factor, provided that the kinetic correlations of the potential carry over to the real alloy. With the CALPHAD $\Gam$, the observed segregation pattern then relaxes 1.5 times more slowly than the database alone predicts (2.0 against 1.4~ms). Correlated motion contributes 0.2~ms of this difference, and the slower simulated tracer diffusivities the rest.

The absolute values are properties of the interatomic models. For pure liquid Ni the modified embedded-atom potential gives tracer diffusivities 11--14\% below quasi-elastic neutron scattering~\cite{meyer_determination_2008}, and the mean tracer diffusivity of the alloy melt at 1607~K is about 10\% above an \textit{ab initio} estimate~\cite{ding_melts_2018}. Neither comparison is corrected for finite-size effects. The correction raises the simulated values and thus reduces the difference for Ni. With the viscosity of this potential, it would amount to about 0.3~\Dunit\ for the 180-atom \textit{ab initio} cell, enough to remove the difference in the mean. The order of the species differs, however, with Cr the fastest in the \textit{ab initio} data and the slowest here. The workflow makes the spread of the modes, its thermodynamic origin and the size of the Darken error measurable and separable, but their values depend on the potential. They can, however, be re-evaluated for any other potential from a few nanoseconds of equilibrium trajectory. A single 5-ns trajectory already reproduces the five-replica eigenvalues of MEAM CoCrFeMnNi to within a few percent (Methods). The comparisons with experiment concern tracer diffusion. The curvature of the Gibbs energy with respect to Cr, which sets the signs of the multicomponent fluxes, is assessed here only through the binary mixing enthalpies, and an independent \textit{ab initio} or machine-learned liquid model would provide the most informative comparison.

Composition series are the natural next step. Together with the temperature series reported here, they would provide the composition dependence that mobility assessments require and that solidification models need as the melt evolves along the solidification path. They would also allow the linear solutions of Fig.~\ref{fig:couple} to be replaced by calculations with composition-dependent matrices. Extending the temperature series into the undercooled melt, where the dynamics of the different species decouple increasingly on cooling~\cite{bartsch_dynamic_2010}, would test the Darken approximation where the correlations it neglects may become more important, at the price of longer trajectories. Machine-learned potentials trained on liquid configurations would further reduce the model dependence of the absolute values. Conversely, the complete matrix is a demanding benchmark for such potentials, because its thermodynamic factor probes the energetics of mixing and its kinetic matrix the collective dynamics.

In principle, the workflow extends to substitutional solid solutions, but both factors are much harder to sample, and in vacancy-mediated diffusion the relevant thermodynamic factor is that of the alloy with its vacancies, a nearly singular matrix~\cite{lee_first-principles_2026}. Composition fluctuations do not relax on MD time scales in a crystal, so the thermodynamic factor requires species exchanges, as in the semi-grand-canonical simulations used here~\cite{sadigh_scalable_2012}, and coherency strains contribute at long wavelengths~\cite{cahn_spinodal_1961}. The kinetic matrix is set by vacancy jumps, which direct MD can sample only near the solidus, where concerted atomic motion can also contribute~\cite{sangiovanni_concerted_2026}. At lower temperatures it would have to come from kinetic Monte Carlo simulations or mean-field theories of the vacancy jumps~\cite{allnatt_atomic_1993,allnatt_high_2016,schuler_kineclue_2020}, as recently done from first principles for a bcc refractory alloy~\cite{lee_diffusion_2026}. Such an extension would give complete Fick matrices for the solid high-entropy alloys whose interdiffusion has been measured~\cite{tsai_sluggish_2013,verma_interdiffusion_2017,vaidya_bulk_2018}.

Beyond the two alloys studied here, the workflow addresses a general gap in the data available to materials modeling. Diffusion matrices of melts enter models of solidification at every scale, from estimates of microsegregation to phase-field simulations of dendritic and rapid solidification in casting, welding and additive manufacturing~\cite{dantzig_solidification_2009,debroy_additive_2018,wang_computational_2024,farias_molecular_2023}.
Yet the liquid mobilities in mobility databases are rarely assessed against measured matrices, and for many elements they are estimated or set to default values, as for six of the nine elements of RHEA in the commercial mobility database used here. We have demonstrated that equilibrium MD can provide internally validated matrices where experiments are lacking. This applies to compositions far from the binary and ternary edges on which assessments rest, and to refractory and reactive melts, whose high liquidus temperatures make diffusion experiments in the liquid particularly difficult. Because the workflow needs only ordinary equilibrium trajectories, the matrices can be computed systematically, for example to constrain mobility models across composition space. The presented workflow derives the complete Fick matrix of the melt thus links interatomic models and CALPHAD databases to continuum models of solidification.

\subsubsection*{METHODS}\label{sec:methods}

\paragraph*{Model equations}

All matrices refer to the molar (number-fixed) reference frame with mole-fraction gradients, with species $N$ as the dependent species (Fe for CoCrFeMnNi, Zr for RHEA). Latin indices $i,j$ label the $N-1$ independent species and Greek indices $\alpha,\beta$ all $N$ species, and $N_{\mathrm{at}}$ denotes the number of atoms in the box. Diffusivities are given in units of $10^{-9}$\,m$^{2}$\,s$^{-1}$.

The Onsager coefficients follow from the species currents, the number fluxes $\mathbf{j}_\alpha(t) = V^{-1}\sum_{k\in\alpha}\mathbf{v}_k(t)$ in the frame of the box of volume $V$, as
\begin{equation}
\Lambda_{\alpha\beta} = \frac{V}{3\rho}\int_0^\infty\langle\mathbf{j}_\alpha(0)\cdot\mathbf{j}_\beta(t)\rangle\,dt ,
\label{eq:lambda}
\end{equation}
which form a symmetric matrix whose diagonal contains the self parts $x_\alpha D^*_\alpha$~\cite{onsager_reciprocal_1931}. The kinetic matrix follows from them as~\cite{wheeler_molecular_2004,krishna_darken_2005}
\begin{equation}
\Delta_{ij} = \Big(\frac{\Lambda_{ij}}{x_j}-\frac{\Lambda_{iN}}{x_N}\Big)- x_i\sum_{k=1}^{N}\Big(\frac{\Lambda_{kj}}{x_j}-\frac{\Lambda_{kN}}{x_N}\Big),
\label{eq:delta}
\end{equation}
for $i,j = 1,\dots,N-1$. Equation~\eqref{eq:delta} does not change when the same velocity is added to all atoms, so the coefficients of the simulation box, in which the total momentum is zero, can be used without a frame correction.

If the velocities of different atoms were uncorrelated, $\Lam$ would be diagonal, $\Lambda_{\alpha\beta} = x_\alpha D^*_\alpha\delta_{\alpha\beta}$, and Eq.~\eqref{eq:delta} would reduce to the generalized Darken form, Eq.~\eqref{eq:darken}. In a box of zero total momentum, however, the currents satisfy $\sum_\alpha m_\alpha\mathbf{j}_\alpha = 0$, so that $\sum_\alpha m_\alpha\Lambda_{\alpha\beta} = 0$ for every $\beta$. The distinct correlations therefore cannot all vanish. In every column of $\Lam$, their mass-weighted sum cancels the positive self part, although the signs of individual coefficients are not fixed. To separate these required correlations from the others, we use that Eq.~\eqref{eq:delta} is unchanged when terms of the form $x_\alpha a_\beta + a_\alpha x_\beta$ are added to $\Lam$ (Supplementary Note~1). Exactly one such term makes the diagonal matrix satisfy the momentum constraint, which gives $\Lam^{\mathrm{D}} = \mathrm{diag}(x_\alpha D^*_\alpha) + \mathbf{x}\mathbf{a}^{\top} + \mathbf{a}\mathbf{x}^{\top}$, with $\mathbf{a}$ given in Supplementary Note~1. Its kinetic matrix is exactly the Darken form, and the added term contains the distinct correlations, of like and unlike species, that momentum conservation alone requires. The remainder, $\Lam - \Lam^{\mathrm{D}}$, contains the correlations beyond the Darken form, which Eq.~\eqref{eq:darken} neglects.

The thermodynamic factor is obtained from the composition fluctuations of the liquid. In a subvolume that exchanges atoms with the surrounding liquid, the numbers of atoms of each species fluctuate, and their covariances per atom form the matrix
\begin{equation*}
S_{\alpha\beta}(0) = \frac{\langle\delta N_\alpha\delta N_\beta\rangle}{\langle N\rangle} = x_\alpha\delta_{\alpha\beta} + \rho x_\alpha x_\beta G_{\alpha\beta},
\end{equation*}
which is also the long-wavelength limit of the partial structure factors. Kirkwood and Buff showed that these covariances are fixed by the integrals $G_{\alpha\beta} = \int_0^\infty[g_{\alpha\beta}(r)-1]\,4\pi r^2\,dr$ of the radial distribution functions, which measure the excess ($G_{\alpha\beta}>0$) or deficit ($G_{\alpha\beta}<0$) of $\beta$ atoms around an $\alpha$ atom~\cite{kirkwood_statistical_1951}. In a simulation they are sampled by subvolumes much smaller than the box, or equivalently by the partial structure factors at small but non-zero $k$. The same covariances measure the thermodynamic response. For such an open subvolume, $\rho S_{\alpha\beta}(0)$ equals the change of the partial density $\rho_\alpha = \rho x_\alpha$ with $\mu_\beta/k_BT$ at constant temperature and volume. The inverse matrix, $\mathbf{A} = (\rho\mathbf{S}(0))^{-1}$, therefore gives the change of the chemical potentials with the partial densities, $A_{\alpha\beta} = \partial(\mu_\alpha/k_BT)/\partial\rho_\beta|_{T,V}$~\cite{oconnell_thermodynamic_1971,ben-naim_molecular_2006}. Interdiffusion, however, takes place at uniform pressure, where a change of composition is accompanied by a change of the total density. Removing this density change with the Gibbs--Duhem relation gives the change of the chemical potentials with composition at constant temperature and pressure, $d(\beta\boldsymbol{\mu}) = \mathbf{M}_p\,d\mathbf{x}$, and from it the thermodynamic factor~\cite{kang_kirkwoodbuff_2008} (Supplementary Note~1) as
\begin{equation}
\mathbf{M}_p = \rho\Big[\mathbf{A} - \frac{\mathbf{A}\mathbf{x}\mathbf{x}^{\top}\mathbf{A}}{\mathbf{x}^{\top}\mathbf{A}\mathbf{x}}\Big],\qquad
\Gamma_{ij} = x_i\,(M_{p,ij} - M_{p,iN}).
\label{eq:gamma}
\end{equation}
The same response gives the curvature of the Gibbs energy. With $x_N$ constraining the sum of the mole fractions, $\beta(\mu_i-\mu_N)$ is the derivative of the Gibbs energy per atom, $\beta g$, with respect to $x_i$, so that its derivatives with respect to the independent mole fractions form the dimensionless Gibbs-energy Hessian,
\begin{equation}
H_{ij} = \frac{\partial\beta(\mu_i-\mu_N)}{\partial x_j}\Big|_{T,p},\qquad
\Hm = \mathbf{P}^{\top}\mathbf{M}_p\mathbf{P}.
\label{eq:hessian}
\end{equation}
Column $j$ of $\mathbf{P}$, $\mathbf{e}_j - \mathbf{e}_N$, is the composition change that raises $x_j$ at the expense of $x_N$, and multiplying by $\mathbf{P}^{\top}$ forms the differences $\mu_i-\mu_N$. $\Hm$ is symmetric and, in a stable liquid, positive definite, because the Gibbs energy per atom of a stable liquid is a strictly convex function of its composition. For an ideal mixture $H_{ij} = \delta_{ij}/x_i + 1/x_N$ and $\Gam = \mathbf{I}$. $\Gam$ and $\Hm$ carry the same information, $\Gamma_{ij} = x_i\,(H_{ij} - \sum_{k<N}x_k H_{kj})$, or $\Gam = (\Hm^{\mathrm{id}})^{-1}\Hm$, so that the eigenvalues of $\Gam$ measure the curvature of the Gibbs energy relative to that of an ideal mixture. We use $\Gam$ in the factorization $\Dm = \Del\Gam$ and $\Hm$ for testing the stability and comparing with the semi-grand-canonical response. Combining Eqs.~\eqref{eq:lambda}--\eqref{eq:gamma}, the Fick matrix can also be written compactly as a single product of the two simulation inputs (Supplementary Note~1),
\begin{equation}
\Dm = \mathbf{E}\,\big(\mathbf{I}-\mathbf{x}\mathbf{1}^{\top}\big)\,\Lam\,\mathbf{M}_p\,\mathbf{P},
\label{eq:compact}
\end{equation}
where $\mathbf{I}-\mathbf{x}\mathbf{1}^{\top}$ converts the fluxes from the frame of the simulation box to the molar frame and $\mathbf{E} = [\,\mathbf{I}_{N-1}\,|\,\mathbf{0}\,]$ keeps the $N-1$ independent species. Equations~\eqref{eq:delta} and \eqref{eq:gamma} follow by splitting this product.

The eigenvalues and eigenvectors of $\Dm$ have two properties that we use (Supplementary Note~1). First, Onsager reciprocity makes $\Dm$ the product of a symmetric Onsager matrix and the Hessian $\Hm$, which is positive definite. The eigenvalues of $\Dm$ are therefore real. Because diffusion cannot decrease the entropy, they are also non-negative, and they are positive for both melts studied here, so that every composition mode relaxes. Second, the eigenvectors are orthogonal with respect to $\Hm$. To second order, the Gibbs energy of a composition disturbance is therefore a sum of separate contributions of its modes, and the mode amplitudes are uncorrelated in equilibrium. A change of the dependent species, or the transformation to the volume-fixed frame with concentration gradients, $\Dm^{V} = \mathbf{B}\Dm\mathbf{B}^{-1}$ (Supplementary Note~1), leaves the eigenvalues unchanged, and also the composition patterns of the eigenvectors once these are expressed as changes of all $N$ mole fractions~\cite{taylor_multicomponent_1993}.

For small wavevectors, the correlation matrix of the concentration modes $c_i(\mathbf{k},t) = \rho_i(\mathbf{k},t) - x_i\rho(\mathbf{k},t)$, with $\rho_\alpha(\mathbf{k},t) = \sum_{j\in\alpha}e^{-i\mathbf{k}\cdot\mathbf{r}_j(t)}$, obeys~\cite{hansen_theory_2013}
\begin{equation}
\mathbf{F}(k,t) = \langle\mathbf{c}(\mathbf{k},t)\,\mathbf{c}^{\dagger}(\mathbf{k},0)\rangle = e^{-k^2\Dm t}\,\mathbf{F}(k,0),
\label{eq:relax}
\end{equation}
so that its normal modes decay at the rates $\lambda_j k^2$ (Eq.~\eqref{eq:modes}). Finally, to leading order in the inverse box length, periodic boundary conditions lower every eigenvalue of $\Dm$ by the same hydrodynamic term~\cite{yeh_system-size_2004,jamali_generalized_2020,celebi_finite-size_2021},
\begin{equation}
\Dm^{\infty} = \Dm + D_{\mathrm{YH}}\mathbf{I},\qquad D_{\mathrm{YH}} = \frac{\xi k_BT}{6\pi\eta L},
\label{eq:yh}
\end{equation}
where $\xi = 2.837297$, $\eta$ is the shear viscosity, and $L$ the box length. Derivations and the reduction to the binary limit, $N = 2$, are given in Supplementary Note~1.

\paragraph*{Molecular dynamics simulations}

All simulations were conducted with LAMMPS~\cite{thompson_lammps_2022} using periodic cubic boxes and, except for one test at 0.5~fs, a time step of 1~fs. The simulations are listed in Supplementary Table~12. CoCrFeMnNi interactions were described by the second-nearest-neighbor modified embedded-atom potential of Choi et al.~\cite{lee_second_2000,choi_understanding_2018}. Boxes of 32\,000 atoms were built by random decoration of an fcc supercell,
heated to 2607~K in 20~ps, held there for another 20~ps, cooled back to 1607~K in 20~ps and finally equilibrated for 50~ps in the canonical ensemble at the zero-pressure density of a preceding isothermal--isobaric simulation ($L = 74.476$~\AA, $\rho = 0.07746$~\AA$^{-3}$). After the thermostat and the total momentum had been removed and a further 20~ps had been discarded, each of five replicas, which differ in decoration and initial velocities, was simulated for 5~ns in the microcanonical ensemble. The species currents were recorded every 5~fs and the unwrapped positions every 10~ps. The replicas averaged 1606--1616~K and showed no significant temperature drift. Because each box starts from a random, i.e., ideal, arrangement of the species, the composition fluctuations at the smallest wavevectors need about a nanosecond to reach their equilibrium amplitude. Discarding the first 1 or 2~ns of each replica nevertheless changes the eigenvalues of $\Gam$ by at most 0.3\% and 0.9\%, respectively. The liquidus of the potential is about 1540~K~\cite{copley_overcoming_2025}, well below the simulated temperature. For the temperature series, boxes prepared in the same way were equilibrated at 1800, 2000, 2250 and 2500~K at the zero-pressure densities of separate isothermal--isobaric simulations ($L = 74.840$, 75.222, 75.720 and 76.228~\AA), and three replicas of 5~ns were simulated at each temperature in the microcanonical ensemble, recording the species currents and the stress tensor every 5~fs and the unwrapped positions every 10~ps. The total energy rises by 0.23--0.80~meV per atom and nanosecond, increasing with temperature, so that the replicas warm by 3--15~K over 5~ns and average within 12~K of their nominal temperatures. With activation energies near 0.6~eV, this raises the transport coefficients by at most about 1\%. These trajectories were analyzed in the same way as those at 1607~K, with the viscosity of each temperature for the finite-size correction. The same analysis applied to the five 1607~K replicas reproduces their eigenvalues of $\Gam$ to within 0.3\% and their Fick eigenvalues to within 0.1\%. Further simulations provided a size series, a 40~ns canonical trajectory (Nos\'e--Hoover thermostat with a coupling constant of 0.1~ps), the stress tensor for the viscosity, and the semi-grand-canonical boxes as described below. Pure liquid Ni was simulated with the same potential in boxes of 4\,000 atoms at 1772 and 1901~K, for 1~ns in the microcanonical ensemble at the zero-pressure density.

RHEA was described by the tabulated Gaussian-approximation potential of Byggm\"astar et al. for the group 4--6 elements~\cite{byggmastar_nine-element_2026,byggmastar_simple_2022}. No melting temperature has been published for this potential, but in heating simulations its bcc solid solution transforms to the liquid near 2000~K~\cite{byggmastar_nine-element_2026}. Its training set includes liquid configurations. A bcc supercell of 54\,000 atoms with random decoration was prepared in the same way. It was heated to 4500~K in 20~ps, held there for 20~ps, cooled to 2500~K in 20~ps and equilibrated for 100~ps at its zero-pressure density ($L = 100.913$~\AA, $\rho = 0.05255$~\AA$^{-3}$), followed by 40~ps in the microcanonical ensemble. Because the tabulated potential was found to drift more than the MEAM in the microcanonical ensemble ($+5$~K\,ns$^{-1}$, scaling with the square of the time step), the five main trajectories of 5~ns used a weakly coupled Nos\'e--Hoover thermostat on the total kinetic energy with a damping time of 1~ps, which kept the temperature at 2500~K with fluctuations of 8.8~K, the canonical value $T\sqrt{2/(3N_{\mathrm{at}})}$ for $N_{\mathrm{at}} = 54\,000$ atoms. Five trajectories of 2.5~ns with a time step of 0.5~fs, otherwise identical, reproduce the eigenvalues of $\Gam$ to within 1.6\%, the Fick eigenvalues to within 2\% and the tracer diffusivities to within 3\% and the viscosity to within 4\% (Supplementary Table~10). At the smallest wavevector of the box, the composition fluctuations relax from their initial amplitude during the first 2~ns, with a relaxation time of about 1~ns, whereas those at larger wavevectors are stationary from the start. Discarding the first 2~ns changes the eigenvalues of $\Gam$ by at most 0.6\%. Common-neighbor analysis finds no crystalline environments at the beginning or the end of any simulation. Nos\'e--Hoover thermostats with coupling times between 0.1 and 10~ps leave diffusivities and viscosities statistically indistinguishable from their microcanonical values~\cite{maginn_best_2019}, and in CoCrFeMnNi a ten times more strongly coupled thermostat changes the Fick eigenvalues by at most 2.4\% (Supplementary Table~10). The species currents and the stress tensor were recorded every 5~fs, and the density modes of the 787 smallest wavevectors ($k\le0.45$~\AA$^{-1}$) and the mean-square displacements of the species every 1~ps.

\paragraph*{Onsager coefficients and tracer diffusivities}

The correlation functions of the species currents (15 for CoCrFeMnNi, 45 for RHEA) were computed by fast Fourier transform over 40~ps and integrated with the trapezoidal rule. After the negative lobe of the cage effect near 0.05~ps, the running integrals settle between 0.3 and 1~ps. $\Lambda_{\alpha\beta}$ (Eq.~\eqref{eq:lambda}) was taken as the mean of the running integral between 1 and 2~ps, where the correlation functions have decayed to their noise level, with errors from ten time blocks. Halving this window or shifting it by 0.2~ps changes the Fick eigenvalues of CoCrFeMnNi by less than 0.4\%, and for RHEA, windows between 0.5--1 and 2--4~ps change them by at most 3\%. In the larger and less viscous RHEA box, the slowest transverse momentum mode decays in about 4~ps, against 1.3~ps for CoCrFeMnNi, and the running integrals still rise by 0.7--1.3\% between the 1--2~ps window and 4--8~ps. This drift is within the window sensitivity quoted above.

Tracer diffusivities were obtained from the Einstein relation,
\begin{equation}
D^*_\alpha = \lim_{t\to\infty}\frac{1}{6N_\alpha t}\sum_{k\in\alpha}\big\langle|\mathbf{r}_k(t)-\mathbf{r}_k(0)|^2\big\rangle ,
\label{eq:einstein}
\end{equation}
where $N_\alpha$ is the number of atoms of species $\alpha$. For CoCrFeMnNi, the mean-square displacements were averaged over all atoms and all time origins of a replica and fitted for lag times between 0.1 and 2.5~ns. The first and second halves of the trajectories give the same values within their errors. For RHEA, the mean-square displacements were accumulated during the simulation and fitted over the second half of each trajectory. The tracer diffusivities are corrected for finite size with the same term $D_{\mathrm{YH}}$ as the eigenvalues of $\Dm$ (Eq.~\eqref{eq:yh}).

\paragraph*{Long-wavelength limit of the structure factors}

The partial structure factors $S_{\alpha\beta}(k) = \langle\mathrm{Re}\,\rho_\alpha(\mathbf{k})\rho_\beta^*(\mathbf{k})\rangle/N_{\mathrm{at}}$ were evaluated for all wavevectors $\mathbf{k} = (2\pi/L)\mathbf{n}$ in a half space up to a cut-off that covers the fit ranges used below. For CoCrFeMnNi they were computed from the 501 stored frames of each replica up to $k = 0.585$~\AA$^{-1}$, the largest upper limit of the fit tested, and for RHEA they were accumulated during the simulation up to $k = 0.45$~\AA$^{-1}$. They were averaged over the vectors of each shell of equal $|\mathbf{n}|^2$, with standard errors from ten time blocks. All $N(N+1)/2$ elements were extrapolated to $k=0$ together with the matrix Ornstein--Zernike form~\cite{savoj_chemical_2026}
\begin{equation}
\mathbf{S}(k)^{-1} = \mathbf{S}(0)^{-1} + k^2\,\mathbf{L},
\label{eq:moz}
\end{equation}
with symmetric $\mathbf{S}(0)^{-1}$ and $\mathbf{L}$, fitted by weighted linear least squares to the elements of $\mathbf{S}(k)^{-1}$ for $k\le0.45$~\AA$^{-1}$ (24 shells for $L = 74.5$~\AA), with one weight per shell, the inverse mean squared standard error of its elements. Equation~\eqref{eq:moz} is the leading term of the small-$k$ expansion of the inverse structure-factor matrix, which is even in $k$ for short-ranged correlations. Expanding the inverse matrix rather than $\mathbf{S}(k)$ itself is the Ornstein--Zernike approximation. The inverse matrix is determined by the direct correlation functions, which are shorter-ranged than the total correlation functions, so that its quadratic form holds to larger $k$~\cite{hansen_theory_2013}. Furthermore, expansions of the direct correlation functions at small $k$ also underlie earlier reciprocal-space Kirkwood--Buff methods~\cite{nichols_improved_2009,busselez_robust_2025}. Neglected terms of order $k^4$ would make the result depend on the upper limit of the fit, which changes the Fick eigenvalues by at most 2.2\% between 0.35 and 0.585~\AA$^{-1}$ (Supplementary Table~10), and, unlike the real-space integrals, the structure factors at non-zero $k$ need no correction for the fixed number of atoms in the box, as the agreement of the three box sizes shows (Fig.~\ref{fig:thermo}a). Other fit forms are compared in Supplementary Note~2. $\Gam$ and $\Hm$ then follow from Eqs.~\eqref{eq:gamma} and \eqref{eq:hessian}, and the implementation was verified against an ideal mixture and an analytic non-ideal model.

\paragraph*{Viscosity and size correction}

The shear viscosity was obtained from the Green--Kubo integral of the stress autocorrelation function,
\begin{equation}
\eta = \frac{V}{k_BT}\int_0^\infty\langle P_{ab}(0)\,P_{ab}(t)\rangle\,dt ,
\label{eq:visc}
\end{equation}
where $V$ is the box volume and $P_{ab}$ runs over the five independent components of the traceless pressure tensor, $P_{xy}$, $P_{xz}$, $P_{yz}$, $(P_{xx}-P_{yy})/2$ and $(P_{yy}-P_{zz})/2$, over which the integrals were averaged. As for the Onsager coefficients, the viscosity was taken as the mean of the running integral between 2 and 4~ps, after it has leveled off and before the noise of the long-time tail dominates~\cite{maginn_best_2019} (Supplementary Note~4). This gives 7.73(17)~mPa\,s for 32\,000 atoms of CoCrFeMnNi, with the standard error from ten time blocks of the single trajectory (7.56 and 7.61~mPa\,s for 4\,000 and 13\,500 atoms), and 5.78(3)~mPa\,s for RHEA, with the standard error over its five trajectories. Equation~\eqref{eq:yh} then gives $D_{\mathrm{YH}} = 0.058$~\Dunit\ for CoCrFeMnNi ($L = 74.5$~\AA) and 0.089~\Dunit\ for RHEA ($L = 100.9$~\AA). As derived for multicomponent mixtures~\cite{jamali_generalized_2020}, the same term is added to every eigenvalue, i.e., $\Dm + D_{\mathrm{YH}}\mathbf{I}$, or $\Del + D_{\mathrm{YH}}\Gam^{-1}$ for the kinetic matrix. For CoCrFeMnNi it was validated with a size series (Results), and half of it is carried as a sensitivity allowance. For RHEA, for which no size series was simulated, the correction is an estimate. The thermodynamic factor shows no size dependence and is not corrected.

\paragraph*{Alternative estimators of the thermodynamic factor}

\emph{Subvolume counting.} In this real-space method~\cite{schnell_thermodynamics_2011,dawass_finite-size_2018}, the atoms of each species were counted in cubes of edge $l = 6$--34~\AA\ placed at random in each frame (200 per edge and frame, including periodic images), and the covariances of the counts, $S_{\alpha\beta}(l) = \mathrm{cov}(N_\alpha,N_\beta)/\langle N\rangle_l$, were fitted with $S_{\alpha\beta}(l) = S_{\alpha\beta}(0)[1-(l/L)^3] + a_{\alpha\beta}/l$. The term $a_{\alpha\beta}/l$ accounts for the correlations cut off at the faces of the cube~\cite{schnell_thermodynamics_2011,kruger_size_2018}, and the factor $1-(l/L)^3$ for the fixed total number of atoms in the box~\cite{cortes-huerto_communication_2016}. Errors are from a jackknife over ten time blocks. The procedure was validated on configurations with known Kirkwood--Buff integrals (Supplementary Note~2).

\emph{Radial distribution functions.} Partial radial distribution functions up to $r = L/2$ were computed with OVITO~\cite{stukowski_visualization_2010} from 501 frames of one replica, with the like-pair normalization $N_\alpha(N_\alpha-1)$. They were corrected for the closed ensemble following Ganguly and van der Vegt~\cite{ganguly_convergence_2013}, in the form of Simon et al.~\cite{simon_kirkwoodbuff_2022} and with the self-exclusion counted once. The corrected functions were integrated with the finite-volume weights of Kr\"uger et al.~\cite{kruger_kirkwoodbuff_2013} over spheres of radius $R$, and the integrals were extrapolated linearly in $1/R$ over $R = 4$--10~\AA. Applied to the exact radial distribution functions of an ideal mixture in a box of the same size and composition, for which all Kirkwood--Buff integrals vanish, the procedure returns $\Gam = \mathbf{I}$ exactly. The dependence on the extrapolation window is shown in Supplementary Note~2.

\emph{Semi-grand-canonical response.} Boxes of 2\,048 atoms at the density of the 32\,000-atom boxes were simulated with Metropolis species exchanges at fixed chemical-potential differences with ten attempts every 20 steps combined with canonical MD~\cite{sadigh_scalable_2012}. In eight boxes of 10~ns, the chemical-potential differences were chosen to displace the composition by $\pm0.04$ along each eigenvector of $\Hm$. The mean compositions were taken after the first nanosecond, and the imposed chemical-potential differences and the compositions of the eight boxes were centered on their means, which absorbs the unknown reference chemical potentials. Because the volume of these boxes is fixed, the total density cannot adjust when the composition changes, and the structure factors predict the response through the Hessian at fixed volume (Supplementary Note~3),
\begin{equation}
\begin{split}
\beta\,\delta(\mu_i-\mu_N) &= \sum_j H^{V}_{ij}\,\delta x_j ,\\
\Hm^{V} &= \Hm + \rho\,\mathbf{P}^{\top}\frac{\mathbf{A}\mathbf{x}\mathbf{x}^{\top}\mathbf{A}}{\mathbf{x}^{\top}\mathbf{A}\mathbf{x}}\mathbf{P},
\end{split}
\label{eq:response}
\end{equation}
where the second term, which is absent at constant pressure, raises the smallest eigenvalue of the Hessian by 7\% and the others by at most 2\%. With the ideal part of the chemical potentials treated exactly and the mean composition of each box known to 0.001--0.002, Eq.~\eqref{eq:response} with $\Hm^{V}$ from the structure factors predicts the excess chemical-potential differences without adjustable parameters, with a slope of 0.99 over all boxes and composition variables.

The response also separates into modes. The eigenvectors $\mathbf{v}_j$ of $\Gam^{V} = (\Hm^{\mathrm{id}})^{-1}\Hm^{V}$ diagonalize both $\Hm^{V}$ and $\Hm^{\mathrm{id}}$, and we normalize them as $\mathbf{v}_j^{\top}\Hm^{\mathrm{id}}\mathbf{v}_k = \delta_{jk}$. Projected onto them, the imposed chemical-potential differences give $\beta\,\delta\mu_j = \sum_i v_{ij}\,\beta\,\delta(\mu_i-\mu_N)$, and the measured composition changes give the chemical-potential differences that an ideal mixture would need for them, $\beta\,\delta\mu_j^{\mathrm{id}} = \sum_{ik} v_{ij}H^{\mathrm{id}}_{ik}\,\delta x_k$. The two are related by $\beta\,\delta\mu_j = \gamma^{V}_j\,\beta\,\delta\mu_j^{\mathrm{id}}$ (Fig.~\ref{fig:thermo}c), where $\gamma^{V}_j = 0.45$, 0.95, 1.46 and 2.53 are the eigenvalues of $\Gam^{V}$. At constant pressure the corresponding eigenvalues of $\Gam$ are 0.42, 0.95, 1.45 and 2.45. A least-squares fit of a symmetric $\Hm^{V}$ to the eight boxes gives the response estimate of the Hessian. Converted to constant pressure with the second term of Eq.~\eqref{eq:response}, taken from the structure factors, it gives the eigenvalues of $\Gam$ in Fig.~\ref{fig:thermo}b. Sixteen further boxes from the tuning of the chemical potentials, at constant pressure and at constant volume over a wider composition range, agree with the prediction to within about 5\% (Supplementary Note~3).

\paragraph*{Relaxation method}

The relaxation method uses the density modes of the 40 smallest wavevectors of the box, which form the six shells with $|\mathbf{n}|^2\le6$. For CoCrFeMnNi these span $k = 0.084$--0.207~\AA$^{-1}$ and were computed from the positions recorded every 10~ps in the five replicas and the canonical trajectory. For RHEA they span $k = 0.062$--0.153~\AA$^{-1}$ and were recorded every 1~ps. From them, the concentration modes of the $N-1$ independent species were formed, and their correlation matrix $F_{ij}(k,t) = \langle c_i(\mathbf{k},t)c_j^*(\mathbf{k},0)\rangle$ was accumulated over lags up to 1.5~ns, over the vectors of each shell and over the trajectories. Small wavevectors keep the measurement in the hydrodynamic regime of Eq.~\eqref{eq:relax}. Even at the largest of them, the fastest mode of CoCrFeMnNi decays over about five stored frames.

Microscopic reversibility, the basis of Onsager reciprocity, requires $\mathbf{F}(k,t)$ to be symmetric. Its antisymmetric part changes sign between trajectories and falls to 2--3\% of the decayed part in the pooled data (Supplementary Note~5), and $\mathbf{F}$ was symmetrized before further analysis. The decay rates were obtained in two steps. First, the matrix $\mathbf{F}(0)^{-1/2}\mathbf{F}(t)\mathbf{F}(0)^{-1/2}$, which is symmetric and equals the identity at $t=0$, was diagonalized at each lag. Its eigenvalues $\phi_j(t)$ are the normalized correlation functions of the normal modes. Second, each mode gives a rate $\lambda_j = -\ln\phi_j(t)/(k^2t)$, which was averaged over the lags at which the mode has decayed to between 85\% and 20\% of its initial value. Standard errors are from the spread over trajectories. The complete matrix, $\Dm(k) = -\ln[\mathbf{F}(t)\mathbf{F}(0)^{-1}]/(k^2t)$, was evaluated at each lag and averaged over a window of lags chosen with the rates of the first step (Supplementary Note~5). The eigenvectors of $\Dm(k)$ give the composition patterns that are compared with those of the primary $\Dm$. A shell is counted as well sampled when the pooled trajectories contain at least 150 decay times of the mode. In Fig.~\ref{fig:relax}a, the normalized correlation functions are averaged over the four well-sampled shells in bins of 0.1 in scaled time and shown until they reach the statistical noise. Equation~\eqref{eq:relax} holds when a concentration mode decays much more slowly than the species currents lose their memory, i.e., when $k^2\lambda_j\tau\ll1$ with $\tau\approx1$~ps the decay time of the current correlations. Here $k^2\lambda_j\tau\le0.02$, so that each mode decays as a single exponential. The equation also neglects the coupling of the concentration modes to the heat mode, which is weak when heat diffuses much faster than mass~\cite{mountain_light_1969}. The agreement with the Green--Kubo\,$\times$\,structure-factor estimate (Fig.~\ref{fig:relax}) bounds the combined effect of these approximations.
The statistical error of a measured rate scales as $1/(k\sqrt{\lambda_j n_k t_{\mathrm{traj}}})$, with $n_k$ the number of vectors in the shell and $t_{\mathrm{traj}}$ the trajectory length (Supplementary Note~5). A precision of 2\% on every eigenvalue, limited by the slowest mode, requires about 90~ns of a 32\,000-atom trajectory at $k = 0.207$~\AA$^{-1}$, against about 15~ns with the Green--Kubo\,$\times$\,structure-factor estimate.

\paragraph*{Mode analysis, validation tests and uncertainties}

The eigenvalues of MEAM CoCrFeMnNi at 1607~K in Table~\ref{tab:modes} are means of the per-replica eigenvalues, with their standard errors. Those of the temperature series and of RHEA, and all eigenvectors, were computed from the replica-mean matrices. The two agree to within 0.01~\Dunit. Eigenvectors are written as composition patterns of all $N$ species, with the dependent species closing the sum, and normalized to their largest component. Modes of different matrices (Darken, $\Gam$, relaxation method) were paired by the similarity of their five-component composition patterns, and all paired patterns differ in direction by less than 8$^\circ$. Figure~\ref{fig:cantor} and Table~\ref{tab:modes} give finite-size-corrected values, whereas comparisons between estimators and between full and Darken matrices (Figs.~\ref{fig:relax}--\ref{fig:rhea}) are made at the simulated box size, at which all of them describe the same simulated dynamics. The validation tests and their outcomes are collected in Supplementary Table~10. Statistical errors are standard errors over replicas, 1--2\% on the eigenvalues of $\Dm$, 0.5--1.5\% on those of $\Gam$ and 0.4--0.7\% on the tracer diffusivities. The eigenvalues of individual 5-ns replicas scatter by 2--4\% (standard deviation) about the five-replica mean, and each replica on its own gives a spread of the spectrum between 3.9 and 4.2.
Systematic contributions come from four sources. The $k\to0$ extrapolation contributes at most 2.2\% for upper fit limits between 0.35 and 0.585~\AA$^{-1}$, and the choice of estimator at most 8\% on the eigenvalues of $\Gam$. For the finite-size term, half of the correction is allowed as a sensitivity margin rather than a statistically calibrated error. The temperature spread of the replicas corresponds to $\pm1.2\%$ in the diffusivities and is already contained in the replica scatter. Adding the statistical error, the fit-range sensitivity (2.2\%) and half the finite-size term in quadrature gives total uncertainties of 2.5--3.6\% on the eigenvalues of $\Dm$. The spread of the alternative estimators of $\Gam$ is not included, because each of them carries its own known bias (finite subvolumes, residual finite-size corrections of the integrals, the composition range of the response boxes). It bounds the choice of estimator rather than the error of the primary estimate. Each replica is analyzed at its own composition, and the replicas are pooled without correction for their temperatures. Only the size-series comparison (Supplementary Note~4) moves each replica to 1607~K. For RHEA, the statistical errors are about 1\%, the Green--Kubo window and the fit range change the eigenvalues by at most 2.9\% and 2.1\%, and the finite-size term, 1.7--3.1\% of the eigenvalues, is an estimate without a size series.

\paragraph*{Linear diffusion calculations}

The examples of Fig.~\ref{fig:couple} use the solutions of the multicomponent diffusion equation for a constant Fick matrix~\cite{toor_solution_1964,stewart_matrix_1964,taylor_multicomponent_1993}. With $\Dm = \mathbf{V}\,\mathrm{diag}(\lambda_j)\,\mathbf{V}^{-1}$, a diffusion couple with compositions $\mathbf{x}_{\mathrm{L}}$ for $z<0$ and $\mathbf{x}_{\mathrm{R}}$ for $z>0$ evolves as
\begin{equation}
\begin{split}
\mathbf{x}(z,t) = \mathbf{x}_{\mathrm{R}} &+ \tfrac12\,\mathbf{V}\,\mathrm{diag}\Big[\mathrm{erfc}\Big(\frac{z}{2\sqrt{\lambda_j t}}\Big)\Big]\\
&\times\mathbf{V}^{-1}\big(\mathbf{x}_{\mathrm{L}}-\mathbf{x}_{\mathrm{R}}\big),
\end{split}
\label{eq:couple}
\end{equation}
and a sinusoidal disturbance of wavevector $k$ decays as $\delta\mathbf{x}(t) = \mathbf{V}\,\mathrm{diag}(e^{-\lambda_j k^2 t})\,\mathbf{V}^{-1}\delta\mathbf{x}(0)$, with the dependent species closing the sum. The decay time is the time at which the norm of the disturbance over all five species first falls to $1/e$ of its initial value. The full and Darken matrices are taken at the simulated box size, as in Fig.~\ref{fig:beyond}, and the CALPHAD matrix is the Fick matrix exported from MOBHEA3 and TCHEA8. The partitioning pattern of the potential is $\delta\mathbf{x} = (-8/3, -8/3, +4, -8/3, +4)$~at.\% and the observed segregation pattern $\delta\mathbf{x} = (-8/3, +4, -8/3, -8/3, +4)$~at.\% for Co, Ni, Cr, Fe and Mn. The composition differences, 5~at.\% in the couple and 4~at.\% of the enriched species in the two patterns, are small, and the composition dependence of the matrices, which was not computed, is neglected. With the finite-size-corrected matrix the decay times of the two patterns are 1.85 and 0.95~ms instead of 1.94 and 0.97~ms, and the cross-diffusion amplitudes of Fig.~\ref{fig:couple}a change by 3\%. Over the five replicas, the standard errors of these decay times are 0.02--0.05~ms and that of the cross-diffusion amplitudes 0.005~at.\%. For the attribution of the differences, the simulated kinetic matrix and the generalized Darken matrices of the simulated and the CALPHAD tracer diffusivities were combined with either thermodynamic factor (Supplementary Table~9). The combination of the simulated $\Del$ with the CALPHAD $\Gam$ in Fig.~\ref{fig:couple}b is equivalent to combining the simulated Onsager coefficients with the assessed Gibbs-energy Hessian, as in a mobility database but with the correlations retained.

\paragraph*{CALPHAD reference data}

The properties of the liquid phase at 1607~K and $x_i = 0.2$ were calculated in Thermo-Calc~\cite{andersson_thermo-calc_2002} with the TCHEA8 thermodynamic and MOBHEA3 mobility databases. The derivatives $\partial(\mu_i-\mu_{\mathrm{Fe}})/\partial x_j$ (divided by $RT$ to give the dimensionless Hessian), the Fick matrix (Fe dependent), the tracer diffusivities, the viscosity (7.35~mPa\,s) and the molar volume were extracted, and $\Gam$ was obtained from the Hessian with the Gibbs--Duhem relation given above. The kinetic matrix implied by the database, $\Dm_{\mathrm{TC}}\Gam_{\mathrm{TC}}^{-1}$, equals the generalized Darken matrix of the exported tracer diffusivities to the precision of the exported values, as expected for the volume-fixed frame of the database, which coincides with the molar frame because the database assigns the same partial molar volume to all substitutional elements. The free-energy curvature of a pair exchange is $\mathbf{d}^{\top}\Hm\,\mathbf{d}/\mathbf{d}^{\top}\Hm^{\mathrm{id}}\mathbf{d}$, where $\mathbf{d}$ is the change of the independent mole fractions when one atom of species $j$ is replaced by one of species $i$, and it equals 1 for the ideal mixture.
For the temperature series the same calculation was made at 1800, 2000, 2250 and 2500~K. TCHEA9 and MOBHEA4 give the same values for this liquid. For RHEA the same calculation was made at 2500~K and $x_i = 1/9$. Only its thermodynamic factor is used, because six of the nine tracer diffusivities carry the same default value.

\paragraph*{Liquid mixing enthalpies}

The five pure liquids and the ten equiatomic binaries of CoCrFeMnNi were simulated with the same potential in boxes of 2\,048 atoms at zero pressure and at 2000 and 2400~K (15~ps at $T+1100$~K, 10~ps of cooling, 40~ps of equilibration and 80~ps of averaging in the isothermal--isobaric ensemble), and $\Delta H_{\mathrm{mix}} = h_{AB} - (h_A + h_B)/2$ was obtained from the enthalpies per atom. The two temperatures agree to within 1.5~kJ\,mol$^{-1}$, and common-neighbor analysis identified no crystalline environments. The values at 2000~K were compared with the liquid of the TCHEA9 database at $x = 0.5$, which describes the five-component liquid identically to TCHEA8 and whose mixing enthalpies do not depend on temperature. Co--Cr ($+9.6$ against $-0.8$~kJ\,mol$^{-1}$) and Cr--Fe ($+7.2$ against $-4.4$) differ by 10--12~kJ\,mol$^{-1}$, Co--Fe and Ni--Fe are 4--6~kJ\,mol$^{-1}$ more attractive in the potential, and the six other binaries, including Cr--Mn ($-5.2$ against $-3.8$) and Ni--Cr ($-0.7$ against $+0.1$), agree to within 1.4~kJ\,mol$^{-1}$.

\backmatter

\subsubsection*{ACKNOWLEDGMENTS}
This work was funded by the Research Council of Finland ({CryDef project, No.~362197}).
The authors acknowledge CSC---IT Center for Science, Finland, for computational resources.

\subsubsection*{COMPETING INTERESTS}
The authors declare no competing financial or non-financial interests.

\subsubsection*{DATA AVAILABILITY}
The LAMMPS input files of the simulations in Supplementary Table~12 and the data supporting this study are available from the corresponding author on request.

\subsubsection*{CODE AVAILABILITY}
The analysis code is available from the corresponding author on request.

\subsubsection*{AUTHOR CONTRIBUTION STATEMENT}
J.K.: formal analysis; methodology; investigation; conceptualization; writing---original draft. T.P.: funding acquisition; supervision; writing---review and editing.

{\def\refname{\subsubsection*{REFERENCES}}
 \def\bibname{
}

\clearpage
\onecolumn
\setcounter{figure}{0}
\setcounter{table}{0}
\setcounter{equation}{0}
\renewcommand{\figurename}{Supplementary Fig.}
\renewcommand{\tablename}{Supplementary Table}
\renewcommand{\thefigure}{\arabic{figure}}
\renewcommand{\thetable}{\arabic{table}}
\renewcommand{\theequation}{S\arabic{equation}}
\renewcommand{\theHfigure}{S\arabic{figure}}
\renewcommand{\theHtable}{S\arabic{table}}
\renewcommand{\theHequation}{S\arabic{equation}}
\begin{center}
{\Large\bfseries Supplementary Information}\\[4pt]
{\large Complete Fick diffusion matrices of multicomponent liquid alloys from equilibrium molecular dynamics}
\end{center}
\noindent Equation numbers without a prefix refer to the main text while numbers with prefix S refer to this document.

\note{1: Compact matrix form of the Fick matrix}

This note derives Eqs.~(2), (6), (7) and (9) of the main text for an arbitrary number of components. The individual steps are detailed in prior literature~\cite{si-wheeler_molecular_2004,si-krishna_darken_2005,si-kang_kirkwoodbuff_2008,si-liu_fick_2011}. Written together in a compact matrix formulation, they give the Fick matrix as a single matrix product of the two simulation inputs, Eq.~\eqref{eq:s_D} (main-text Eq.~(9)), which is the form used in the analysis code, and they show which property of the result follows from which assumption. Steps~1--4 derive this product. Step~5 splits it into the kinetic matrix and the thermodynamic factor and gives the Darken limit, Step~6 rewrites it in a symmetric form from which the properties of the eigenvalues and eigenvectors follow, and Step~7 relates the same Gibbs-energy Hessian to the concentration correlations used by the relaxation method. The symbols are collected in Supplementary Table~\ref{tab:s_symbols}.

\paragraph{Notation.} Greek indices $\alpha,\beta = 1,\dots,N$ run over all species and Latin indices $i,j = 1,\dots,N-1$ over the independent ones, and species $N$ is denoted here as the dependent species. Column vectors of length $N$ are the mole fractions $\xv$ and the vector of ones $\one$, and $\mathbf{e}_\alpha$ is the $\alpha$th unit vector. Two constant matrices select the independent species and express the constraint $\one^{\top}\xv = 1$:
\begin{equation}
\mathbf{E} = \big[\,\mathbf{I}_{N-1}\;\big|\;\mathbf{0}\,\big],\qquad
\mathbf{P} = \big[\,\mathbf{e}_1-\mathbf{e}_N,\;\dots,\;\mathbf{e}_{N-1}-\mathbf{e}_N\,\big].
\label{eq:s_EP}
\end{equation}
$\mathbf{E}$ ($(N-1)\times N$) keeps the first $N-1$ components of a vector. $\mathbf{P}$ ($N\times(N-1)$) maps a change of the independent mole fractions $\tilde{\xv}$ to the change of all $N$ of them, $d\xv = \mathbf{P}\,d\tilde{\xv}$, in which the dependent species absorbs the change, $dx_N = -\sum_i d\tilde{x}_i$. Three identities follow directly from these definitions,
\begin{equation}
\mathbf{E}\mathbf{P} = \mathbf{I}_{N-1},\qquad \mathbf{P}^{\top}\one = 0,\qquad \mathbf{P}\mathbf{E} = \mathbf{I}-\mathbf{e}_N\one^{\top}.
\label{eq:s_EPid}
\end{equation}
The first states that the independent components of $\mathbf{P}\,d\tilde{\xv}$ are $d\tilde{\xv}$ itself. The second states that every column of $\mathbf{P}$ conserves the total number of atoms. Applied to the chemical potentials, $\mathbf{P}^{\top}\boldsymbol{\mu} = (\mu_1-\mu_N,\dots,\mu_{N-1}-\mu_N)^{\top}$ is therefore unchanged when the same constant is added to all $\mu_\alpha$, as it must be, because only differences of chemical potentials drive interdiffusion. The third rebuilds a vector of $N$ components from its first $N-1$ components whenever the components sum to zero, because $\mathbf{P}\mathbf{E}\,\mathbf{v} = \mathbf{v}-\mathbf{e}_N(\one^{\top}\mathbf{v})$. With these identities the constraint on the mole fractions is handled by matrix products alone, without eliminating the dependent species by hand. They are used in Steps~6 and~7 to express the Fick matrix and the concentration correlations through the Gibbs-energy Hessian.

\paragraph{Step 1: fluxes in the molar frame.} Let $\mathbf{j}$ be the vector of the number fluxes of the $N$ species in the frame of the simulation box, in which the total momentum vanishes (each Cartesian component is treated separately). In the molar (number-fixed) frame the fluxes are measured relative to the mean atomic velocity,
\begin{equation}
\mathbf{J} = \Pj\,\mathbf{j},\qquad \one^{\top}\mathbf{J} = 0,
\label{eq:s_J}
\end{equation}
so that only the $N-1$ fluxes $\tilde{\mathbf{J}} = \mathbf{E}\mathbf{J}$ are independent. A common velocity $u$ added to all atoms changes the box-frame fluxes by $\rho u\,\xv$ and leaves $\mathbf{J}$ unchanged, because
\begin{equation}
\Pj\,\xv = 0 .
\label{eq:s_shift}
\end{equation}
Because $\one^{\top}\xv = 1$, the matrix $\Pj$ acts as a projector, and it follows that $\Pj^2 = \Pj$. The Green--Kubo coefficients are computed from the box-frame currents, so this projector is part of the final expression for $\Dm$.

\paragraph{Step 2: linear response.} Near equilibrium the box-frame fluxes are linear in the gradients of the reduced chemical potentials $\beta\mu_\alpha$,
\begin{equation}
\mathbf{j} = -\rho\,\Lam\,\nabla(\beta\boldsymbol{\mu}),
\label{eq:s_onsager}
\end{equation}
where $\Lam$ is the matrix of Green--Kubo coefficients of Eq.~(5)~\cite{si-onsager_reciprocal_1931,si-hansen_theory_2013}. It is symmetric by Onsager reciprocity and positive semidefinite because the entropy production, which is proportional to $\nabla(\beta\boldsymbol{\mu})^{\top}\Lam\,\nabla(\beta\boldsymbol{\mu})$, cannot be negative. The normalization can be verified with non-interacting tracers: then $\Lambda_{\alpha\alpha} = x_\alpha D^*_\alpha$ and $\nabla\beta\mu_\alpha = \nabla\rho_\alpha/\rho_\alpha$, and Eq.~\eqref{eq:s_onsager} reduces to Fick's law for each species.

\paragraph{Step 3: chemical potentials at constant temperature and pressure.} The long-wavelength composition fluctuations determine the derivatives of the chemical potentials with respect to the partial densities $\rho_\alpha = \rho x_\alpha$ at constant temperature and volume~\cite{si-kirkwood_statistical_1951,si-oconnell_thermodynamic_1971,si-ben-naim_molecular_2006},
\begin{equation}
d(\beta\boldsymbol{\mu}) = \mathbf{A}\,d\boldsymbol{\rho},\qquad \mathbf{A} = \big(\rho\,\mathbf{S}(0)\big)^{-1}.
\label{eq:s_A}
\end{equation}
In a diffusion couple the pressure is uniform, so a change of composition is accompanied by the change of the total density $\rho$ that keeps the pressure constant. The Gibbs--Duhem relation at constant temperature, $dp = \sum_\alpha\rho_\alpha\,d\mu_\alpha$, reads $\beta\,dp = \rho\,\xv^{\top}d(\beta\boldsymbol{\mu}) = \rho\,\xv^{\top}\mathbf{A}\,d\boldsymbol{\rho}$ with Eq.~\eqref{eq:s_A}, so that the condition $dp = 0$ becomes
\begin{equation}
\xv^{\top}\mathbf{A}\,d\boldsymbol{\rho} = 0 .
\label{eq:s_GD}
\end{equation}
With $d\boldsymbol{\rho} = \rho\,d\xv + \xv\,d\rho$, which follows from $\rho_\alpha = \rho x_\alpha$, Eq.~\eqref{eq:s_GD} fixes the density change, and inserting it into Eq.~\eqref{eq:s_A} gives
\begin{equation}
d\rho = -\rho\,\frac{\xv^{\top}\mathbf{A}\,d\xv}{\xv^{\top}\mathbf{A}\xv},\qquad
d(\beta\boldsymbol{\mu}) = \mathbf{M}_p\,d\xv,\qquad
\mathbf{M}_p = \rho\Big[\mathbf{A}-\frac{\mathbf{A}\xv\xv^{\top}\mathbf{A}}{\xv^{\top}\mathbf{A}\xv}\Big],
\label{eq:s_Mp}
\end{equation}
the constant-pressure matrix of Eq.~(7)~\cite{si-kang_kirkwoodbuff_2008}. $\mathbf{M}_p$ is symmetric and annihilates the composition vector,
\begin{equation}
\mathbf{M}_p\,\xv = 0 ,
\label{eq:s_GDp}
\end{equation}
which is the Gibbs--Duhem relation at constant temperature and pressure, $\sum_\alpha x_\alpha\,d\mu_\alpha = 0$ for every change of composition. With $d\xv = \mathbf{P}\,d\tilde{\xv}$ the chemical-potential gradients follow from the gradients of the independent mole fractions,
\begin{equation}
\nabla(\beta\boldsymbol{\mu}) = \mathbf{M}_p\mathbf{P}\,\nabla\tilde{\xv} .
\label{eq:s_grad}
\end{equation}

\paragraph{Step 4: the Fick matrix.} Inserting Eqs.~\eqref{eq:s_onsager} and \eqref{eq:s_grad} into Eq.~\eqref{eq:s_J} gives the independent molar-frame fluxes,
\begin{equation}
\tilde{\mathbf{J}} = \mathbf{E}\,\Pj\,\mathbf{j} = -\rho\,\mathbf{E}\,\Pj\,\Lam\,\mathbf{M}_p\mathbf{P}\,\nabla\tilde{\xv},
\end{equation}
and comparing with Eq.~(1), $\tilde{\mathbf{J}} = -\rho\,\Dm\,\nabla\tilde{\xv}$, gives
\begin{equation}
\boxed{\;\Dm = \mathbf{E}\,\Pj\,\Lam\,\mathbf{M}_p\,\mathbf{P}\;}
\label{eq:s_D}
\end{equation}
Equation~\eqref{eq:s_D} contains the two simulation inputs, $\Lam$ from the species currents and $\mathbf{M}_p$ from the structure factors, and otherwise only the mole fractions. A relative velocity of two frames changes every flux by a multiple of $\xv$, so Green--Kubo coefficients computed in the two frames differ by terms of the form $\xv\mathbf{a}^{\top}+\mathbf{b}\xv^{\top}$. Both drop out of Eq.~\eqref{eq:s_D}, the first by Eq.~\eqref{eq:s_shift} and the second by Eq.~\eqref{eq:s_GDp}, so the coefficients of the simulation box can be used without a frame correction.

\paragraph{Step 5: kinetic matrix and thermodynamic factor.} The thermodynamic factor of Eq.~(2) collects the rows of $\mathbf{M}_p\mathbf{P}$ that belong to the independent species,
\begin{equation}
\Gam = \tilde{\mathbf{X}}\,\mathbf{E}\,\mathbf{M}_p\mathbf{P},\qquad \tilde{\mathbf{X}} = \mathrm{diag}(x_1,\dots,x_{N-1}),
\label{eq:s_Gamma}
\end{equation}
which is Eq.~(7) element by element. The row of species $N$ follows from Eq.~\eqref{eq:s_GDp}, $x_N(\mathbf{M}_p\mathbf{P})_{Nj} = -\sum_i x_i(\mathbf{M}_p\mathbf{P})_{ij}$, so that the whole matrix is a fixed linear map of $\Gam$:
\begin{equation}
\mathbf{M}_p\mathbf{P} = \mathbf{Q}\,\Gam,\qquad
Q_{ij} = \frac{\delta_{ij}}{x_i},\qquad Q_{Nj} = -\frac{1}{x_N},\qquad \xv^{\top}\mathbf{Q} = 0 .
\label{eq:s_Q}
\end{equation}
Inserting Eq.~\eqref{eq:s_Q} into Eq.~\eqref{eq:s_D} factorizes the Fick matrix as in Eq.~(2), $\Dm = \Del\,\Gam$, with the kinetic matrix
\begin{equation}
\Del = \mathbf{E}\,\Pj\,\Lam\,\mathbf{Q} .
\label{eq:s_Delta}
\end{equation}
Its elements are those of Eq.~(6): the product $\Lam\mathbf{Q}$ has the elements
\begin{equation}
(\Lam\mathbf{Q})_{\alpha j} = \frac{\Lambda_{\alpha j}}{x_j}-\frac{\Lambda_{\alpha N}}{x_N},
\end{equation}
and the projector subtracts $x_i$ times the sum over $\alpha$. Equation~\eqref{eq:s_Delta} is again unchanged by the frame-dependent parts of $\Lam$, now because of Eq.~\eqref{eq:s_shift} and $\xv^{\top}\mathbf{Q} = 0$. If the distinct velocity correlations vanish, $\Lam$ is diagonal with elements $x_\alpha D^*_\alpha$. Then $(\Lam\mathbf{Q})_{ij} = \delta_{ij}D^*_j$ for $i<N$ and $(\Lam\mathbf{Q})_{Nj} = -D^*_N$, so that the column sums are $D^*_j - D^*_N$, and Eq.~\eqref{eq:s_Delta} becomes the generalized Darken matrix
\begin{equation}
\Delta^{\mathrm{D}}_{ij} = \delta_{ij}\,D^*_i - x_i\,\big(D^*_j - D^*_N\big).
\label{eq:s_darken}
\end{equation}

\paragraph{Darken form in a box of zero momentum.} In the simulation box the total momentum vanishes, so that the mass-weighted sum of each column of $\Lam$ vanishes,
\begin{equation}
\sum_{\alpha} m_\alpha\,\Lambda_{\alpha\beta} = 0 ,
\label{eq:s_mom}
\end{equation}
which a diagonal $\Lam$ cannot satisfy. Because terms of the form $\xv\mathbf{a}^{\top}+\mathbf{a}\xv^{\top}$ drop out of Eq.~\eqref{eq:s_Delta}, the matrix
\begin{equation}
\Lam^{\mathrm{D}} = \mathrm{diag}(x_\alpha D^*_\alpha) + \xv\mathbf{a}^{\top}+\mathbf{a}\xv^{\top}
\label{eq:s_LamD}
\end{equation}
has the same kinetic matrix, Eq.~\eqref{eq:s_darken}, for any $\mathbf{a}$. Inserted into Eq.~\eqref{eq:s_mom}, it requires $m_\beta x_\beta D^*_\beta + \bar m\,a_\beta + s\,x_\beta = 0$ for every $\beta$, with $\bar m = \sum_\alpha x_\alpha m_\alpha$ and $s = \sum_\alpha m_\alpha a_\alpha$. Multiplying by $m_\beta$ and summing gives $s$, and the unique solution is
\begin{equation}
a_\alpha = -\frac{x_\alpha\,(m_\alpha D^*_\alpha + s)}{\bar m},\qquad s = -\frac{1}{2\bar m}\sum_\beta m_\beta^2\,x_\beta D^*_\beta .
\end{equation}
$\Lam^{\mathrm{D}}$ is positive semidefinite, with the vector of masses as its null vector. The added term $\xv\mathbf{a}^{\top}+\mathbf{a}\xv^{\top}$ contains the distinct correlations, of like and unlike species, that momentum conservation alone requires, and the remainder $\Lam-\Lam^{\mathrm{D}}$ contains the correlations beyond the Darken form that the main text quantifies.

\paragraph{Step 6: symmetric form.} The Hessian of the Gibbs energy per atom with respect to the independent mole fractions is
\begin{equation}
\Hm = \mathbf{P}^{\top}\mathbf{M}_p\mathbf{P},\qquad H_{ij} = \frac{\partial\beta(\mu_i-\mu_N)}{\partial x_j}\bigg|_{T,p},
\label{eq:s_H}
\end{equation}
which is symmetric, and positive definite in a stable liquid because every small change of composition raises the Gibbs energy. By Eq.~\eqref{eq:s_GDp}, $\PjT\mathbf{M}_p = \mathbf{M}_p$, and by Eq.~\eqref{eq:s_EPid}, $\PjT\mathbf{E}^{\top}\mathbf{P}^{\top} = \PjT$. Together,
\begin{equation}
\mathbf{M}_p\mathbf{P} = \PjT\,\mathbf{E}^{\top}\,\Hm ,
\label{eq:s_MpH}
\end{equation}
and Eq.~\eqref{eq:s_D} becomes
\begin{equation}
\Dm = \tilde{\mathbf{L}}\,\Hm,\qquad
\tilde{\mathbf{L}} = \mathbf{E}\,\Pj\,\Lam\,\PjT\,\mathbf{E}^{\top}.
\label{eq:s_L}
\end{equation}
$\tilde{\mathbf{L}}$ is the Onsager matrix of the molar-frame fluxes conjugate to the forces $\nabla\beta(\mu_i-\mu_N)$. It is symmetric because $\Lam$ is due to Onsager reciprocity~\cite{si-onsager_reciprocal_1931}, and positive semidefinite because $\Lam$ is. The Fick matrix is therefore similar to a symmetric matrix. In the composition variables $\Hm^{1/2}\delta\tilde{\xv}$, in which the Gibbs energy of a disturbance is a sum of squares, the Fick matrix becomes
\begin{equation}
\Hm^{1/2}\,\Dm\,\Hm^{-1/2} = \Hm^{1/2}\,\tilde{\mathbf{L}}\,\Hm^{1/2},
\label{eq:s_sym}
\end{equation}
Its eigenvalues are therefore real and non-negative. They are positive when $\tilde{\mathbf{L}}$ is positive definite, as for both melts studied here. Because $\Hm^{1/2}\mathbf{v}_j$ are the eigenvectors of the symmetric matrix on the right, the right eigenvectors $\mathbf{v}_j$ of $\Dm$ satisfy
\begin{equation}
\mathbf{v}_j^{\top}\,\Hm\,\mathbf{v}_k = 0\qquad (j\ne k).
\label{eq:s_orth}
\end{equation}
For a composition disturbance $\delta\tilde{\xv} = \sum_j a_j\mathbf{v}_j$, the Gibbs energy to second order, $\tfrac12\,\delta\tilde{\xv}^{\top}\Hm\,\delta\tilde{\xv} = \tfrac12\sum_j a_j^2\,\mathbf{v}_j^{\top}\Hm\,\mathbf{v}_j$ per atom in units of $k_BT$, is therefore a sum of separate contributions of the modes. By Eq.~\eqref{eq:s_F0} below, the equilibrium covariance of the composition disturbances is proportional to $\Hm^{-1}$, so that the covariance of the amplitudes, $\mathbf{a} = \mathbf{V}^{-1}\delta\tilde{\xv}$ with $\mathbf{V} = [\mathbf{v}_1,\dots,\mathbf{v}_{N-1}]$, is proportional to $(\mathbf{V}^{\top}\Hm\mathbf{V})^{-1}$, which is diagonal by Eq.~\eqref{eq:s_orth}. The amplitudes of the diffusion modes are therefore uncorrelated in equilibrium, and independent if the long-wavelength fluctuations are Gaussian~\cite{si-kirkaldy_diffusion_1963,si-desre_relaxation_2001}. Combining Eqs.~\eqref{eq:s_Gamma} and \eqref{eq:s_MpH} gives the relation between the two thermodynamic matrices used in the main text,
\begin{equation}
\Gam = \tilde{\mathbf{X}}\,\big(\mathbf{I}-\tilde{\one}\tilde{\xv}^{\top}\big)\,\Hm,\qquad
\Gamma_{ij} = x_i\Big(H_{ij}-\sum_{k=1}^{N-1}x_kH_{kj}\Big),
\label{eq:s_GH}
\end{equation}
with $\tilde{\one}$ and $\tilde{\xv}$ the first $N-1$ components of $\one$ and $\xv$. For an ideal mixture, $\Hm^{\mathrm{id}}_{ij} = \delta_{ij}/x_i + 1/x_N$ and $\Gam = \mathbf{I}$.

\paragraph{Step 7: concentration fluctuations.} The same Hessian sets the equal-time correlations of the concentration modes of Eq.~(10) at long wavelength. With $\mathbf{c} = \mathbf{E}\Pj\boldsymbol{\rho}(\mathbf{k})$,
\begin{equation}
\lim_{k\to0}\frac{\mathbf{F}(k,0)}{N_{\mathrm{at}}} = \mathbf{E}\,\Pj\,\mathbf{S}(0)\,\PjT\,\mathbf{E}^{\top} = \Hm^{-1},
\label{eq:s_F0}
\end{equation}
the multicomponent form of the Bhatia--Thornton relation between concentration fluctuations and the curvature of the Gibbs energy~\cite{si-bhatia_structural_1970}. To verify the last equality, one may write $\mathbf{C} = \mathbf{E}\Pj$ and multiply by $\Hm = \mathbf{P}^{\top}\mathbf{M}_p\mathbf{P}$. The identity used in Step~6 gives $\mathbf{C}^{\top}\mathbf{P}^{\top} = \PjT$, and Eq.~\eqref{eq:s_GDp} gives $\PjT\mathbf{M}_p = \mathbf{M}_p$, so that $\mathbf{C}\,\mathbf{S}(0)\,\mathbf{C}^{\top}\Hm = \mathbf{C}\,\mathbf{S}(0)\,\mathbf{M}_p\mathbf{P}$. With Eq.~\eqref{eq:s_Mp} and $\rho\,\mathbf{S}(0)\mathbf{A} = \mathbf{I}$, $\mathbf{S}(0)\mathbf{M}_p = \mathbf{I}-\xv\xv^{\top}\mathbf{A}/(\xv^{\top}\mathbf{A}\xv)$. Because $\mathbf{C}\xv = 0$, only $\mathbf{C}\mathbf{P} = \mathbf{E}\mathbf{P}-\mathbf{E}\xv\,\one^{\top}\mathbf{P} = \mathbf{I}_{N-1}$ remains, by the first two identities of Eq.~\eqref{eq:s_EPid}. With Eq.~\eqref{eq:s_L}, the relaxation law of Eq.~(10) becomes
\begin{equation}
\frac{\mathbf{F}(k,t)}{N_{\mathrm{at}}} = e^{-k^2\tilde{\mathbf{L}}\Hm t}\,\Hm^{-1},
\label{eq:s_Ft}
\end{equation}
which is symmetric at all times. In the relaxation data, reciprocity therefore appears as the symmetry of the correlation matrix itself, and $\Dm$ and $\Hm$ are measured from the same matrix (Supplementary Note~5).

\paragraph{Dependent species and reference frame.} Choosing another dependent species, or another set of independent composition variables, is a linear and invertible map $\tilde{\mathbf{y}} = \mathbf{T}\tilde{\xv}$, under which
\begin{equation}
\Dm' = \mathbf{T}\,\Dm\,\mathbf{T}^{-1}.
\label{eq:s_sim}
\end{equation}
The volume-fixed frame with molar-concentration gradients is reached by
\begin{equation}
\Dm^{V} = \mathbf{B}\,\Dm\,\mathbf{B}^{-1},\qquad B_{ik} = \delta_{ik} - c_i\big(\bar V_k - \bar V_N\big),
\end{equation}
where $c_i$ are number concentrations and $\bar V_k$ the partial volumes per atom of Eq.~\eqref{eq:s_vbar}~\cite{si-taylor_multicomponent_1993}. Both are similarity transformations evaluated at the reference composition, i.e., they relate linearized descriptions of the same state, so the eigenvalues are invariant, and so are the eigenvector patterns once they are expressed as changes of the $N$ mole fractions. For MEAM CoCrFeMnNi this holds to machine precision for all five choices of the dependent species, and the elements of the volume-fixed matrix differ from the molar ones by less than 0.1~\Dunit.

\paragraph{Binary limit.} For $N = 2$, Eqs.~\eqref{eq:s_Delta} and \eqref{eq:s_Gamma} reduce to
\begin{equation}
\Delta = \frac{x_2}{x_1}\Lambda_{11} + \frac{x_1}{x_2}\Lambda_{22} - 2\Lambda_{12},\qquad
\Gamma = \frac{1}{1+\rho x_1x_2\,(G_{11}+G_{22}-2G_{12})} = \frac{x_1x_2}{S_{cc}(0)},
\label{eq:s_binary}
\end{equation}
where $G_{\alpha\beta}$ are the Kirkwood--Buff integrals and $S_{cc}$ is the Bhatia--Thornton concentration structure factor~\cite{si-ben-naim_molecular_2006,si-bhatia_structural_1970}. Without distinct velocity correlations, $\Delta = x_2D^*_1 + x_1D^*_2$, and $D = \Delta\Gamma$ is Darken's equation~\cite{si-darken_diffusion_1948}. In general it is Darken's equation multiplied by the dynamic correlation (Manning) factor $\Delta/(x_2D^*_1+x_1D^*_2)$. The implementation of Eq.~\eqref{eq:s_Mp} agrees with the cofactor form of Kirkwood--Buff theory~\cite{si-ben-naim_molecular_2006,si-kang_kirkwoodbuff_2008} to numerical precision for $N = 2$--5 and 9; the explicit ternary and quaternary expressions used in earlier MD studies~\cite{si-liu_fick_2012,si-fingerhut_thermodynamic_2020} are special cases of the same inversion.

\paragraph{Further quantities from the same inversion.} The matrix $\mathbf{A}$ also gives the partial volumes per atom and two compressibilities~\cite{si-kirkwood_statistical_1951,si-ben-naim_molecular_2006},
\begin{equation}
\bar{\mathbf{V}} = \frac{\mathbf{A}\xv}{\rho\,\xv^{\top}\mathbf{A}\xv},
\label{eq:s_vbar}
\end{equation}
\begin{equation}
\rho k_BT\,\kappa_T = \frac{1}{\xv^{\top}\mathbf{S}(0)^{-1}\xv},\qquad
\rho k_BT\,\kappa_{T,\Delta\mu} = S_{NN}(0) = \sum_{\alpha\beta}S_{\alpha\beta}(0),
\label{eq:s_comp}
\end{equation}
the isothermal compressibility at fixed composition and that at fixed chemical-potential differences. They differ by the multicomponent form of the Bhatia--Thornton dilatation term~\cite{si-bhatia_structural_1970},
\begin{equation}
\rho k_BT\,\big(\kappa_{T,\Delta\mu}-\kappa_T\big) = \rho^2\,\Delta\bar{\mathbf{V}}^{\top}\,\Hm^{-1}\,\Delta\bar{\mathbf{V}},\qquad \Delta\bar V_i = \bar V_i-\bar V_N .
\label{eq:s_dilat}
\end{equation}
A stable liquid requires $\mathbf{S}(0)$ and $\Hm$ to be positive definite and $S_{NN}(0)$ to be positive. Supplementary Table~\ref{tab:s_thermo} lists these quantities for MEAM CoCrFeMnNi.

\begin{table}[!htbp]
\centering
\caption{\textbf{Symbols.}}
\label{tab:s_symbols}
\small
\begin{tabular}{l>{\raggedright\arraybackslash}p{0.66\textwidth}}
\toprule
$N$, $N_{\mathrm{at}}$, $x_\alpha$, $\rho$ & number of species, number of atoms in the box, mole fractions, total number density \\
$\mathbf{E}$, $\mathbf{P}$, $\mathbf{Q}$ & selection, constraint and Gibbs--Duhem matrices, Eqs.~\eqref{eq:s_EP} and \eqref{eq:s_Q} \\
$\Lambda_{\alpha\beta}$ & Onsager (Green--Kubo) coefficients of the total species currents, Eq.~(5) \\
$\Del$, $\Gam$, $\Dm$ & kinetic matrix, thermodynamic factor, Fick matrix, Eqs.~(6), (7) and (2) \\
$\Del^{\mathrm{D}}$ & generalized Darken kinetic matrix, main-text Eq.~(4) and Eq.~\eqref{eq:s_darken}; built from the tracer diffusivities $D^*_\alpha$ of main-text Eq.~(12) \\
$\Lam^{\mathrm{D}}$ & Onsager matrix of the Darken form that satisfies momentum conservation, Eq.~\eqref{eq:s_LamD} \\
$\tilde{\mathbf{L}}$ & symmetric Onsager matrix of the molar-frame fluxes, Eq.~\eqref{eq:s_L} \\
$\lambda_j$, $\mathbf{v}_j$, $\gamma_j$ & eigenvalues and right eigenvectors of $\Dm$; eigenvalues of $\Gam$ \\
$S_{\alpha\beta}(k)$, $G_{\alpha\beta}$ & partial structure factors; Kirkwood--Buff integrals \\
$\mathbf{A}$, $\mathbf{M}_p$ & $(\rho\mathbf{S}(0))^{-1}$; its projection at constant pressure, Eq.~\eqref{eq:s_Mp} \\
$\Hm$, $\Hm^{V}$, $\Hm^{\mathrm{id}}$ & Gibbs-energy Hessian at constant pressure, the corresponding free-energy curvature at fixed volume, and the Hessian of the ideal mixture; Eqs.~(8) and (15) \\
$\mathbf{F}(k,t)$ & correlation matrix of the concentration modes, Eq.~(10) \\
$\eta$, $D_{\mathrm{YH}}$ & shear viscosity, Eq.~(14); Yeh--Hummer finite-size term, Eq.~(11) \\
\botrule
\end{tabular}
\end{table}

\begin{table}[!htbp]
\centering
\caption{\textbf{Thermodynamic quantities of liquid MEAM CoCrFeMnNi at 1607~K from $\mathbf{S}(0)$.} Five-replica means at the simulated box size with standard errors; the Hessians refer to the basis Co, Ni, Cr, Mn (Fe dependent).}
\label{tab:s_thermo}
\small
\tabSthermo
\end{table}

\note{2: Estimators of the thermodynamic factor}

Supplementary Table~\ref{tab:s_est} lists the eigenvalues of $\Gam$ from all estimators used in this work, and Supplementary Fig.~\ref{fig:s_hess} compares the corresponding Hessians with the CALPHAD description and the ideal mixture.

\paragraph{Structure factors at small wavevector.} The wavevectors of a cubic box of edge $L$ are $\mathbf{k} = (2\pi/L)\mathbf{n}$ with integer $\mathbf{n}$; they form shells of equal $|\mathbf{n}|^2$, the first at $k = 2\pi/L$. The partial structure factors are even functions of $k$,
\begin{equation}
S_{\alpha\beta}(k) = x_\alpha\delta_{\alpha\beta} + \rho x_\alpha x_\beta\int_0^\infty 4\pi r^2\,h_{\alpha\beta}(r)\,\frac{\sin kr}{kr}\,dr = S_{\alpha\beta}(0) + O(k^2),
\label{eq:s_Sk}
\end{equation}
because the expansion of $\sin(kr)/(kr)$ contains only even powers of $k$, whose coefficients, the even moments of the total correlation functions $h_{\alpha\beta}$, are finite for short-ranged correlations~\cite{si-hansen_theory_2013}. The same holds for the inverse matrix, which motivates the form of Eq.~(13).

\paragraph{Fit range.} Supplementary Fig.~\ref{fig:s_fit}a,b shows how the Fick eigenvalues depend on the range of the fit. Upper limits between 0.35 and 0.585~\AA$^{-1}$ change them by at most 2\%, whereas below 0.35~\AA$^{-1}$ the fit contains too few shells and the scatter grows. Removal of the smallest shells, which also carry the largest statistical errors, changes the eigenvalues by less than 1\%. The fitted matrix also reproduces the directly measured number--number structure factor (Supplementary Fig.~\ref{fig:s_fit}c), a sum over all fifteen elements and therefore a test of the correlations between them, although not of independent data. Two alternatives to the fit of main-text Eq.~(13) were tested. Quadratic fits of the elements of $\mathbf{S}(k)$ itself, each with its own weights, give similar eigenvalues but overestimate $S_{NN}(0)$ by about 30\%, because $S_{NN}(0)$ is a small sum of large elements of both signs, in which small errors of the individual extrapolations accumulate. Extrapolating only the concentration sector, $\mathbf{H}^{-1}(k) = \mathbf{C}\,\mathbf{S}(k)\,\mathbf{C}^{\top}$ with $\mathbf{C} = \mathbf{E}\Pj$ (Eq.~\eqref{eq:s_F0}), with the same form and weights reproduces the eigenvalues of $\Hm$ of every replica to within 0.1\%, so that the curvature does not depend on how the density sector is fitted.

\begin{figure}[!htbp]
\centering
\includegraphics[width=\textwidth]{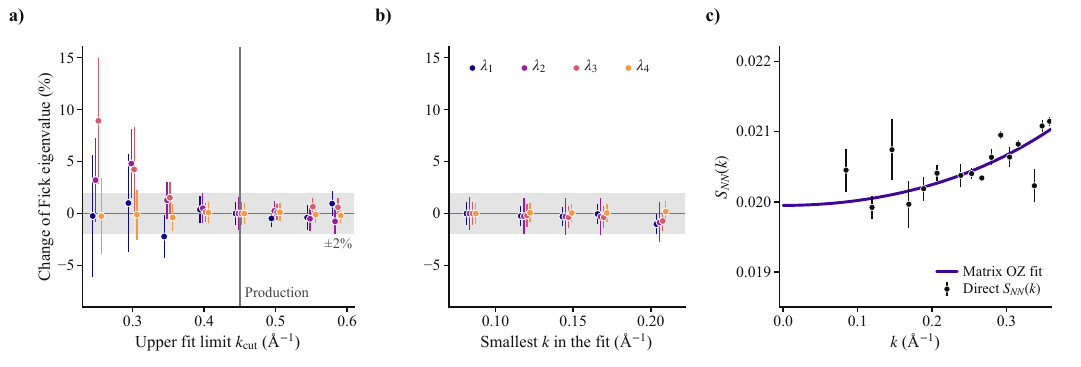}
\caption{\textbf{Extrapolation of the structure factors to $k=0$.} \textbf{a}, Change of the four Fick eigenvalues of MEAM CoCrFeMnNi (simulated box size; mean and standard error over five replicas) when the upper limit of the matrix Ornstein--Zernike fit, Eq.~(13), is varied, relative to the value of 0.45~\AA$^{-1}$ used in the main text (vertical line), with $\pm2\%$ shaded. \textbf{b}, The same for the lower limit, given as the smallest wavevector included in the fit. \textbf{c}, Directly measured number--number structure factor $S_{NN}(k) = \sum_{\alpha\beta}S_{\alpha\beta}(k)$ (points; mean and standard error over replicas) and the sum of the elements of the fitted matrix model (line).}
\label{fig:s_fit}
\end{figure}

\begin{table}[!htbp]
\centering
\caption{\textbf{Eigenvalues of the thermodynamic factor of MEAM CoCrFeMnNi from all estimators.} Standard errors in units of the last digit in parentheses: over five replicas for the structure factor, ten-block jackknife for subvolume counting. The real-space estimators use 501 frames of replica 1 and are compared with the structure-factor values of the same replica. The response values come from a least-squares Hessian of the eight designed boxes (Supplementary Note~3), and the relaxation values from $\mathbf{F}(k,0)$ of the three best-sampled shells (Supplementary Note~5).}
\label{tab:s_est}
\small
\tabSestimators
\end{table}

\paragraph{Radial distribution functions.} Without the corrections described in Methods, the matrix $\mathbf{S}(0)$ obtained by integrating the radial distribution functions of the same trajectories is not positive definite. With them, and with the extrapolation window fixed before the comparison, the eigenvalues of $\Gam$ agree with the structure-factor values of the same replica to within 4\%. Supplementary Fig.~\ref{fig:s_alt}a shows the dependence on the window: the stiffest eigenvalue is stable, whereas the softest grows when the window is moved outwards, where the integrand is dominated by the noise of the tails.

\paragraph{Subvolume counting.} This method counts atoms directly in real space, following the small-system method of Schnell et al.~\cite{si-schnell_thermodynamics_2011} and its finite-size analysis~\cite{si-kruger_size_2018,si-dawass_finite-size_2018,si-cortes-huerto_communication_2016}. In each stored frame, cubes of edge $l$ are placed at random positions in the box (200 per edge and frame, with periodic images), the atoms of each species inside each cube are counted, and the covariances of the counts, normalized by the mean number of atoms in the cube, $S_{\alpha\beta}(l) = \mathrm{cov}(N_\alpha,N_\beta)/\langle N\rangle_l$, are computed for ten edges between 6 and 34~\AA. A cube that is large compared with the range of the correlations but small compared with the box behaves as an open system, and its $S_{\alpha\beta}(l)$ would then equal $S_{\alpha\beta}(0)$. Cubes in a simulation box are neither, and two finite-size effects are removed by the fit
\begin{equation}
S_{\alpha\beta}(l) = S_{\alpha\beta}(0)\Big[1-\Big(\frac{l}{L}\Big)^{3}\Big] + \frac{a_{\alpha\beta}}{l}
\label{eq:s_subvol}
\end{equation}
(Supplementary Fig.~\ref{fig:s_alt}b). The surface term $a_{\alpha\beta}/l$ accounts for the correlations of atoms near the faces of the cube with atoms outside it, which the count misses. It scales with the ratio of surface to volume and dominates for small cubes~\cite{si-schnell_thermodynamics_2011,si-kruger_size_2018}. The bracket accounts for the fixed total number of atoms in the box: a cube that occupies the fraction $f = (l/L)^3$ of the box can exchange atoms only with the remainder, which suppresses its fluctuations by the factor $1-f$~\cite{si-cortes-huerto_communication_2016}. With $l/L$ up to 0.46 this is a 10\% effect for the largest cubes, and an extrapolation in $1/l$ that omits it biases $S_{\alpha\beta}(0)$. For non-interacting atoms the bracket is exact, because the counts then follow binomial statistics, with variance $N_\alpha f(1-f)$ for species $\alpha$. Equation~\eqref{eq:s_subvol} is the finite-volume Kirkwood--Buff expression of Cortes-Huerto et al.~\cite{si-cortes-huerto_communication_2016,si-dawass_finite-size_2018}, $G_{\alpha\beta}(V,V_0) = G^{\infty}_{\alpha\beta}(1-V/V_0) - (V/V_0)\,\delta_{\alpha\beta}/\rho_\alpha + C_{\alpha\beta}/V^{1/3}$, written for $S_{\alpha\beta} = x_\alpha\delta_{\alpha\beta} + \rho x_\alpha x_\beta G_{\alpha\beta}$. Their term $-(V/V_0)\,\delta_{\alpha\beta}/\rho_\alpha$ becomes the ideal part of the factor $1-(l/L)^3$, and $a_{\alpha\beta} = \rho x_\alpha x_\beta C_{\alpha\beta}$.

The implementation was validated on two configurations with known Kirkwood--Buff integrals, generated with the box size and species counts of the 32\,000-atom boxes and analyzed in the same way. The first consists of randomly placed, non-interacting atoms, an ideal mixture with all $G_{\alpha\beta} = 0$ and $\Gam = \mathbf{I}$. In the second, a dimer model, 3\,200 Co--Cr pairs at a fixed separation of 2.5~\AA\ are placed at random among the other atoms, which gives a known positive $G_{\mathrm{CoCr}}$. For the ideal mixture the measured $S_{\alpha\beta}(l)$ agree with $x_\alpha\delta_{\alpha\beta}[1-(l/L)^3]$ within their statistical errors at every edge, and the fit returns $\Gam$ to within 2.3\%. For the dimer model it recovers $\Gam$ to within 3\%. The remainder comes mainly from an edge term proportional to $l^{-2}$ that Eq.~\eqref{eq:s_subvol} omits. The statistical errors are from a jackknife over ten time blocks, which also accounts for the overlap of the cubes within a frame. For the simulated melt, the deviations from the structure-factor values of the same replica correspond to one to four jackknife standard errors.

\begin{figure}[!htbp]
\centering
\includegraphics[width=\textwidth]{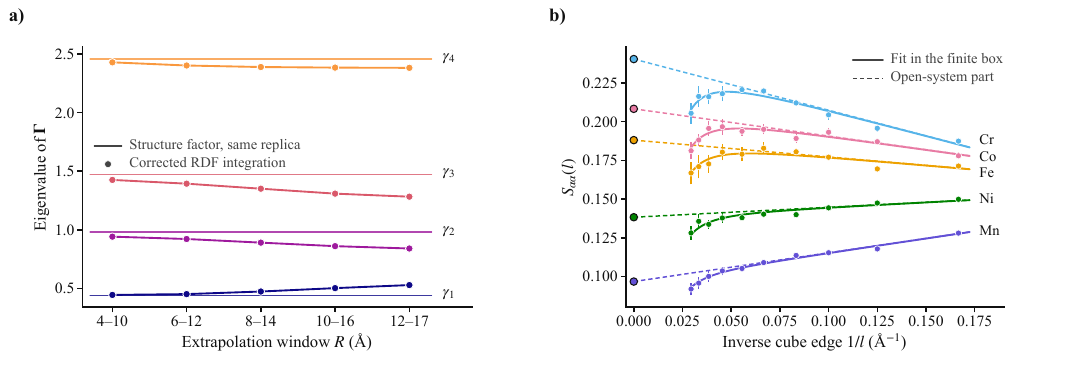}
\caption{\textbf{Real-space estimators of the thermodynamic factor} (replica 1, 501 frames). \textbf{a}, Eigenvalues of $\Gam$ from the corrected integration of the radial distribution functions versus the window of the $1/R$ extrapolation (points), with the structure-factor values of the same replica (lines). The window 4--10~\AA\ was fixed before the comparison. \textbf{b}, Like-pair subvolume fluctuations $S_{\alpha\alpha}(l)$ versus inverse cube edge (points), with the fit of Eq.~\eqref{eq:s_subvol} (solid) and its open-system part $S_{\alpha\alpha}(0)+a_{\alpha\alpha}/l$ (dashed), which ends at the extrapolated $S_{\alpha\alpha}(0)$ (circles).}
\label{fig:s_alt}
\end{figure}

\note{3: Semi-grand-canonical response}

\paragraph{Simulations.} The boxes of 2\,048 atoms ($L = 29.79$~\AA) described in Methods combine canonical MD with LAMMPS \texttt{fix atom/swap} in semi-grand mode~\cite{si-sadigh_scalable_2012,si-thompson_lammps_2022}, and the velocities are rescaled to conserve the kinetic energy when an exchange changes the mass. For the eight designed boxes, the chemical-potential differences of the equiatomic box were displaced by
\begin{equation}
\delta\big(\beta\Delta\boldsymbol{\mu}\big) = \Hm^{V}\,\delta\tilde{\xv},\qquad \delta\tilde{\xv} = \pm0.04\,\mathbf{u}_j ,
\label{eq:s_design}
\end{equation}
where $\mathbf{u}_j$ are the eigenvectors of $\Hm$ and $\Delta\mu_i = \mu_i-\mu_N$. Supplementary Table~\ref{tab:s_sgc} lists these boxes together with two earlier sets of eight boxes from the tuning of the chemical potentials, which cover a wider composition range.

\paragraph{Hessian at fixed volume.} In a box of fixed volume and particle number the total density cannot change, so a composition change $d\tilde{\xv}$ changes the partial densities by $d\boldsymbol{\rho} = \rho\,\mathbf{P}\,d\tilde{\xv}$, without the density adjustment of Eq.~\eqref{eq:s_Mp}. Equation~\eqref{eq:s_A} then gives
\begin{equation}
d\big(\beta\Delta\boldsymbol{\mu}\big) = \Hm^{V}\,d\tilde{\xv},\qquad
\Hm^{V} = \rho\,\mathbf{P}^{\top}\mathbf{A}\,\mathbf{P} = \Hm + \rho\,\mathbf{P}^{\top}\frac{\mathbf{A}\xv\xv^{\top}\mathbf{A}}{\xv^{\top}\mathbf{A}\xv}\,\mathbf{P},
\label{eq:s_HV}
\end{equation}
which is Eq.~(15). At constant pressure, the density adjustment relaxes part of the chemical-potential change, so that $\Hm$ is softer than $\Hm^{V}$. The additional term is positive semidefinite and of rank one, and it stiffens mainly the softest mode (Supplementary Table~\ref{tab:s_thermo}).

\paragraph{Response.} The ideal part of the chemical potentials is subtracted exactly, and the excess part is compared with the prediction
\begin{equation}
\beta\,\delta\Delta\mu_i - \delta\ln\frac{x_i}{x_N} = \sum_j\big(H^{V}_{ij}-H^{\mathrm{id}}_{ij}\big)\,\delta x_j ,
\label{eq:s_resp}
\end{equation}
with $\Hm^{\mathrm{id}}$ evaluated at the equiatomic composition. Each set is centered on its own mean, which absorbs the unknown reference chemical potentials. The slope of the observed against the predicted left-hand side, fitted to all boxes of a set, is one if the structure-factor Hessian is exact. Supplementary Table~\ref{tab:s_sgc} gives the slopes, and main-text Fig.~3c shows the designed set resolved into the eigenvectors of $\Gam^{V}$ (Methods). The tuning sets give slightly larger slopes, which reflects the non-linearity of the response over their wider composition range. For main-text Fig.~3b, an unconstrained symmetric $\Hm^{V}$ was fitted by least squares to the designed boxes and converted to constant pressure with Eq.~\eqref{eq:s_HV}. In the designed set the slopes of the four composition variables separately lie between 0.98 and 1.02, and the fitted Hessian reproduces the predicted excess couplings of Cr: $H^{V}_{\mathrm{CrCo}}-H^{\mathrm{id}}_{\mathrm{CrCo}} = +3.2\pm0.4$ against $+3.20$, $H^{V}_{\mathrm{CrMn}}-H^{\mathrm{id}}_{\mathrm{CrMn}} = -4.1\pm0.3$ against $-4.30$, and $H^{V}_{\mathrm{CrCr}}-H^{\mathrm{id}}_{\mathrm{CrCr}} = -1.4\pm0.3$ against $-1.20$. The CALPHAD Hessian has $-0.3$ and $+1.2$ for the first two.

\begin{table}[!htbp]
\centering
\caption{\textbf{Semi-grand-canonical simulations.} Boxes of 2\,048 atoms at 1607~K. Mole fractions give the range over all species and boxes of a set. Reference is the structure-factor Hessian for the ensemble of the set, and Slope is the least-squares slope of the observed against the predicted excess chemical-potential differences, Eq.~\eqref{eq:s_resp}.}
\label{tab:s_sgc}
\small
\tabScampaigns
\end{table}

\begin{figure}[!htbp]
\centering
\includegraphics[width=0.55\textwidth]{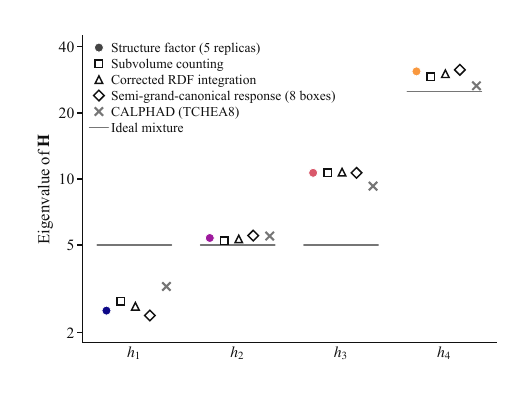}
\caption{\textbf{Gibbs-energy Hessian of MEAM CoCrFeMnNi from all estimators.} Eigenvalues of $\Hm$ (constant pressure) from the structure factors (colored), subvolume counting, corrected radial-distribution-function integration and the response of the designed semi-grand-canonical boxes (converted from fixed volume to constant pressure), compared with TCHEA8 (crosses) and the ideal mixture (bars at 5, three-fold, and 25, the eigenvalues of the ideal-mixture Hessian $H_{ij} = 5(\delta_{ij}+1)$).}
\label{fig:s_hess}
\end{figure}

\note{4: Green--Kubo integrals, viscosity and finite size}

The running Green--Kubo integrals of the species currents (Supplementary Fig.~\ref{fig:s_gk}a) settle after the negative lobe of the cage effect near 0.05~ps. The like-pair coefficients are positive and the unlike-pair coefficients negative, consistent with momentum conservation in the box frame, Eq.~\eqref{eq:s_mom}, which fixes the mass-weighted sum of each column but not the signs of individual coefficients.

The running integral of the stress autocorrelation function of the 32\,000-atom box (Supplementary Fig.~\ref{fig:s_gk}b) rises until about 2~ps and stays within 1\% of its mean between 2 and 4~ps, before the noise of the long-time tail dominates. The viscosity of all boxes was taken as the mean over this window, which for this box gives 7.73~mPa\,s. For RHEA the running integral is flat from about 1.2~ps, and windows within 1--4~ps give 5.77--5.80~mPa\,s. The viscosity of MEAM CoCrFeMnNi shows no size dependence, with 7.56(10), 7.61(6) and 7.73(17)~mPa\,s for 4\,000, 13\,500 and 32\,000 atoms. A linear extrapolation in $1/N$ gives 7.65(9)~mPa\,s, with a slope that differs from zero by 0.6 of its standard error. Unlike the diffusivities, the shear viscosity has no hydrodynamic finite-size term~\cite{si-yeh_system-size_2004,si-celebi_finite-size_2021}, and the value of the 32\,000-atom box is used without extrapolation.

 Supplementary Fig.~\ref{fig:s_gk}c,d shows the Fick eigenvalues and the tracer diffusivities for the three box sizes. Without correction, the values of the smaller boxes lie below those of the 32\,000-atom boxes, as expected from Eq.~(11). The Fick eigenvalues of the smaller boxes use $\Gam$ of the 32\,000-atom boxes, which shows no size dependence. After the Yeh--Hummer term and a correction of each replica to 1607~K, the Fick eigenvalues of the three sizes agree within their standard errors and the tracer diffusivities to within 2\%. For this correction, each quantity (tracer diffusivities, diagonal elements of $\Del$, Fick eigenvalues) was given an Arrhenius temperature dependence, with the slope fitted to the temperature series at 1607--2500~K (Supplementary Note~8). The off-diagonal elements of $\Dm$, which Eq.~(11) leaves unchanged, show no size trend either. $D_{\mathrm{CoCr}}$ and $D_{\mathrm{MnCr}}$ of the 4\,000- and 13\,500-atom boxes agree with the 32\,000-atom values to within 0.02~\Dunit\ (at most 0.5 combined standard errors), and the twelve off-diagonal elements to within 0.04~\Dunit\ root-mean-square.

\begin{figure}[!htbp]
\centering
\includegraphics[width=\textwidth]{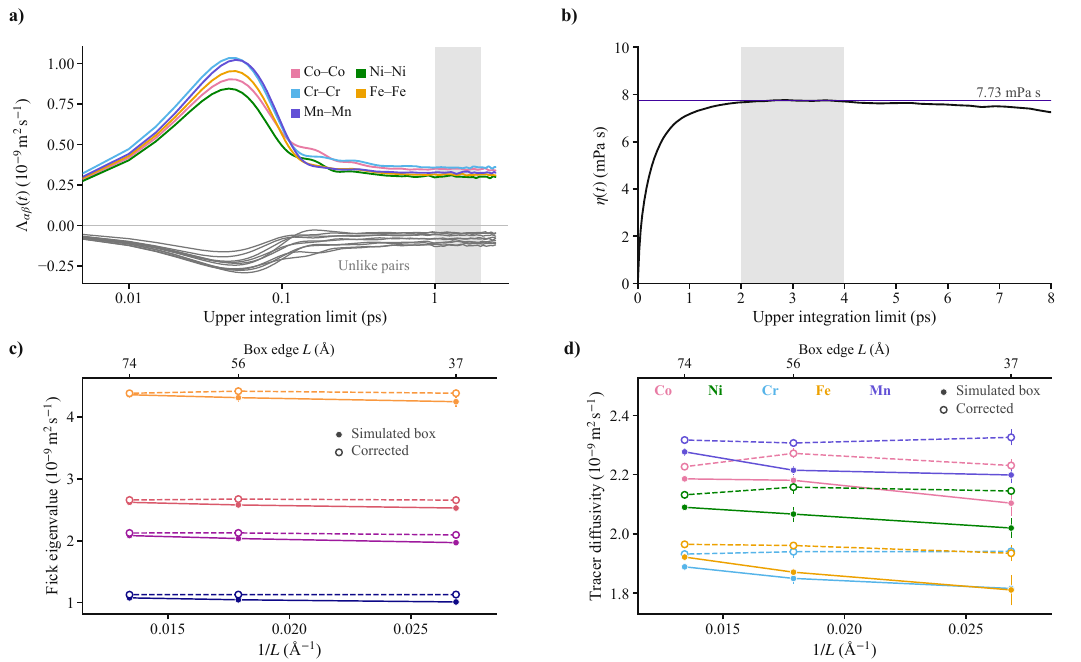}
\caption{\textbf{Green--Kubo integrals, viscosity and box size.} \textbf{a}, Running Green--Kubo integrals $\Lambda_{\alpha\beta}(t)$ of replica 1 (like pairs colored, unlike pairs grey), with the 1--2~ps window shaded. \textbf{b}, Running Green--Kubo integral of the stress autocorrelation function of the 32\,000-atom box, with the 2--4~ps window shaded and its mean (line). \textbf{c}, Fick eigenvalues (with $\Gam$ of the 32\,000-atom boxes) and \textbf{d}, tracer diffusivities versus inverse box edge (box edge on the top axis), at the simulated size (filled) and after the Yeh--Hummer correction and a correction of each replica to 1607~K (open). Error bars are standard errors over replicas (three for 4\,000 and 13\,500 atoms, five for 32\,000).}
\label{fig:s_gk}
\end{figure}

\note{5: Relaxation method}

\paragraph{Statistical precision.} At small $k$ the concentration modes relax slowly, the slowest one in about a nanosecond at the two smallest shells, meaning that a trajectory contains few independent decays. The relative error of a measured rate behaves as
\begin{equation}
\frac{\sigma_j}{\lambda_j} = \frac{C}{k\sqrt{\lambda_j\,n_k\,t_{\mathrm{traj}}}} ,
\label{eq:s_err}
\end{equation}
with $n_k$ the number of wavevectors in the shell, $t_{\mathrm{traj}}$ the trajectory length and $C\approx1.4$ fitted to the scatter between replicas. A precision of 2\% on the slowest mode at $k = 0.207$~\AA$^{-1}$ ($n_k = 12$) therefore requires about 90~ns of a 32\,000-atom trajectory. For comparison, the five 5-ns replicas determine the eigenvalues of the Green--Kubo\,$\times$\,structure-factor matrix to 1.0--1.6\%, so that 2\% requires about 15~ns.

\paragraph{Full matrix.} Beyond the eigenvalues of main-text Fig.~4, Eqs.~(10) and \eqref{eq:s_F0} give the complete matrices through the principal matrix logarithm,
\begin{equation}
\Dm(k) = -\frac{1}{k^2t}\,\ln\!\big[\mathbf{F}(k,t)\,\mathbf{F}(k,0)^{-1}\big],\qquad
\Hm(k) = N_{\mathrm{at}}\,\mathbf{F}(k,0)^{-1},
\label{eq:s_logm}
\end{equation}
averaged over the three best-sampled shells and, in each shell, over the lags at which the fastest mode, according to the mode-wise rates of the relaxation method itself, has decayed by between 5 and 80\% (8--13 lags of 10~ps). The matrix logarithm is real at all of these lags. At longer lags the fastest mode has decayed into the noise and biases the logarithm. A window extending to the lag at which the slowest mode has decayed by 80\% lowers the largest eigenvalue of $\Dm(k)$ from 4.25 to 3.82~\Dunit\ and triples the root-mean-square deviation from the primary matrix. $\Gam(k)$ follows from $\Hm(k)$ by Eq.~\eqref{eq:s_GH}. Supplementary Fig.~\ref{fig:s_relax} compares them with the Green--Kubo\,$\times$\,structure-factor matrices at the simulated box size. The elements that set the cross-diffusion of main-text Fig.~6a agree closely, $D_{\mathrm{CoCr}} = 1.08$ and $D_{\mathrm{MnCr}} = -1.23$~\Dunit\ against 1.11 and $-1.30$, and each of the five 5-ns replicas and the canonical trajectory on their own give the same signs of the Co and Mn responses in the Cr-for-Fe couple. Equation~\eqref{eq:s_Ft} requires the measured correlation matrix to be symmetric at all lags. Its antisymmetric part changes sign between trajectories and falls from 2--30\% of the decayed part in single trajectories to 2--3\% in the pooled data, as expected for statistical noise. The correlation matrix was therefore symmetrized before the logarithm, which makes $\tilde{\mathbf{L}} = \Dm(k)\Hm(k)^{-1}$ symmetric by construction. Its elements agree with the Green--Kubo values, Eq.~\eqref{eq:s_L}, to within 0.01~\Dunit. For RHEA, whose eight eigenvalues lie close together, the spectrum measured at small $k$ spreads outwards when fewer than about 30 decays per replica are sampled and converges to the primary values as the sampling improves (main-text Fig.~7b).

\begin{figure}[!htbp]
\centering
\includegraphics[width=\textwidth]{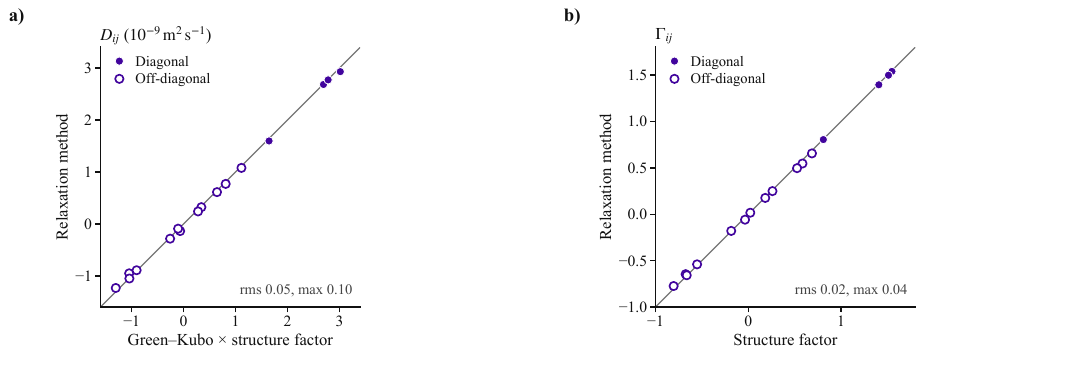}
\caption{\textbf{Full matrices from the relaxation method.} \textbf{a}, Elements of $\Dm$ from the matrix logarithm of $\mathbf{F}(k,t)$, Eq.~\eqref{eq:s_logm} (three best-sampled shells, five replicas and 40~ns of a canonical trajectory), against the Green--Kubo\,$\times$\,structure-factor matrix at the simulated box size. \textbf{b}, Elements of $\Gam$ from $\mathbf{F}(k,0)$ at the finite wavevectors of these shells against the structure-factor estimate extrapolated to $k=0$, which accounts for part of the deviation. Lines have slope 1; root-mean-square and maximum deviations are given in each panel.}
\label{fig:s_relax}
\end{figure}

As a further test, the matrix of the five microcanonical replicas predicts the decay of the composition correlations in the 40~ns canonical trajectory, $\mathbf{F}_{\mathrm{pred}}(k,t) = \exp(-k^2\Dm t)\,\mathbf{F}(k,0)$, with $\mathbf{F}(k,0)$ measured in that trajectory. Averaged over lags of 10~ps to 1~ns and shells 3--6, the normalized deviation is 0.032 for the full matrix, equal to the statistical noise expected for 40~ns, and 0.050 for the generalized Darken matrix with the same $\Gam$.

\note{6: Matrices and model comparisons}

Supplementary Table~\ref{tab:s_cantor} gives the matrices of MEAM CoCrFeMnNi at the simulated box size with their standard errors over five replicas, and the finite-size-corrected Fick matrix. Supplementary Tables~\ref{tab:s_rheaG} and \ref{tab:s_rheaD} give $\Gam$ and $\Dm$ of RHEA with Zr as the dependent species. Supplementary Table~\ref{tab:s_checks} compares the interatomic models with experiment and with the CALPHAD descriptions. Supplementary Table~\ref{tab:s_hybrid} attributes the differences between the simulated and the CALPHAD predictions of main-text Fig.~6 to the kinetic and the thermodynamic factor. The signs of the cross-diffusion, and which of the two disturbance patterns relaxes more slowly, follow $\Gam$.

For RHEA, the full and the generalized Darken matrices differ by 10\% in the norm $\|\Hm^{1/2}(\Dm-\Dm^{\mathrm{D}})\Hm^{-1/2}\|_2$ relative to $\|\Hm^{1/2}\Dm\Hm^{-1/2}\|_2$, and composition disturbances such as Cr for Ti, Hf for W or Mo for Nb evolve with differences of 4--14\% between the two matrices over the first one to two orders of magnitude of their decay. The sixth and seventh eigenvalues, 4.54 and 4.62~\Dunit, differ by only about their combined standard error, so that only their common two-dimensional eigenspace is well defined.

The correlations beyond the Darken form, $\Lam-\Lam^{\mathrm{D}}$ (Supplementary Note~1), are weaker in RHEA than in MEAM CoCrFeMnNi. Relative to the self parts $x_\alpha D^*_\alpha$, their Frobenius norm is 0.05 against 0.16, and their diagonal elements lie within 4\% against $+11\%$ (Cr) to $-9\%$ (Mn). In the norm $\|\mathbf{M}\|_{\Hm} = \|\Hm^{1/2}\mathbf{M}\Hm^{-1/2}\|_2$, which does not depend on the choice of the dependent species, the kinetic matrices differ from their Darken forms by $\|\Del-\Del^{\mathrm{D}}\|_{\Hm}/\|\Del^{\mathrm{D}}\|_{\Hm} = 0.08$ against 0.26 (simulated box size). For the kinetic matrix alone, the full eigenvalues lie between 0.90 and 1.15 times the Darken ones in MEAM CoCrFeMnNi and between 0.96 and 1.03 times in RHEA. Combined with the simulated $\Gam$, the ranges become 0.82--1.29 and 0.94--1.05. The kinetics of MEAM CoCrFeMnNi combined with the CALPHAD $\Gam$ give ratios of 0.91, 1.02, 1.08 and 0.98, from the slowest to the fastest mode, and a spread of the eigenvalues of 3.4.

\paragraph{Fitted mobilities.} A mobility database could, in principle, absorb the correlations into effective mobilities. To test this, the five tracer diffusivities in the generalized Darken matrix were treated as free parameters and combined with the simulated $\Gam$ of MEAM CoCrFeMnNi at 1607~K (simulated box size). Minimizing the sum of the squared relative errors of the four eigenvalues of $\Dm$ leaves errors of $-9$, $-7$, $+7$ and $+7\%$, tilts the five-component composition patterns by 7--42$^\circ$ (against 0.6--4$^\circ$ with the simulated tracer diffusivities) and requires a Mn value of 1.08~\Dunit, less than half of its tracer diffusivity (2.28~\Dunit). Minimizing instead the deviation from the whole matrix, $\|\Hm^{1/2}(\Dm^{\mathrm{fit}}-\Dm)\Hm^{-1/2}\|_{\mathrm{F}}$, keeps the patterns within 7$^\circ$ but underestimates the two slowest eigenvalues by 28 and 15\%. Both least-squares fits converge to the same minimum from 300 random starting points, with each mobility varied by up to a factor of 4.5 about its tracer value. No set of mobilities therefore reproduces both the rates and the patterns. The generalized Darken matrix is a diagonal matrix of tracer diffusivities plus a term of rank one, so its five parameters reach only a restricted family of spectra and eigenvectors, and the correlations of the simulated $\Lam$ lie outside this family.

\begin{table}[!htbp]
\centering
\caption{\textbf{Matrices of liquid MEAM CoCrFeMnNi at 1607~K.} Five-replica means at the simulated box size ($L = 74.5$~\AA) with the standard error in units of the last digit in parentheses; basis Co, Ni, Cr, Mn (Fe dependent), molar frame. $\Del$ and $\Dm$ in \DunitIn; $\Gam$ dimensionless. The last block is the finite-size-corrected Fick matrix, Eq.~(11), with $D_{\mathrm{YH}} = 0.058$~\Dunit; because the correction shifts every eigenvalue by the same amount, it changes only the diagonal elements.}
\label{tab:s_cantor}
\small
\tabSmatrices
\end{table}

\begin{table}[!htbp]
\centering
\caption{\textbf{Thermodynamic factor of RHEA at 2500~K.} Five-replica mean; Zr dependent. Standard errors of the elements 0.001--0.008.}
\label{tab:s_rheaG}
\small
\tabSrheaGamma
\end{table}

\begin{table}[!htbp]
\centering
\caption{\textbf{Fick matrix of RHEA at 2500~K} (simulated box size, \DunitIn). Five-replica mean; Zr dependent.}
\label{tab:s_rheaD}
\small
\tabSrheaD
\end{table}

\begin{table}[!htbp]
\centering
\caption{\textbf{Interatomic models against experiment and CALPHAD.} Model values from the modified embedded-atom potential for Ni and CoCrFeMnNi and from the tabulated Gaussian-approximation potential for RHEA. Diffusivities in \DunitIn, without the finite-size correction: CoCrFeMnNi at the simulated box size (32\,000 atoms), pure Ni in boxes of 4\,000 atoms.}
\label{tab:s_checks}
\small
\begin{tabular}{llll}
\toprule
Quantity & Model & Reference & Source of reference \\
\midrule
Ni, pure liquid, $D^*$ at 1772~K & 3.06 & 3.54 & QENS~\cite{si-meyer_determination_2008} \\
Ni, pure liquid, $D^*$ at 1901~K & 3.90 & 4.37 & QENS~\cite{si-meyer_determination_2008} \\
CoCrFeMnNi, mean $D^*$ at 1607~K & 2.07 & 1.87 & \textit{ab initio} MD~\cite{si-ding_melts_2018} \\
CoCrFeMnNi, density (g\,cm$^{-3}$) & 7.21 & 6.98 & TCHEA8 \\
CoCrFeMnNi, viscosity (mPa\,s) & 7.73 & 7.35 & TCHEA8 \\
CoCrFeMnNi, $D^*$ of Co, Ni, Cr, Fe, Mn & 2.19, 2.09, 1.89, 1.92, 2.28 & 3.06, 2.94, 1.80, 2.55, 3.32 & MOBHEA3 \\
RHEA, density (g\,cm$^{-3}$) & 9.45 & 9.19 & TCHEA8 \\
RHEA, viscosity (mPa\,s) & 5.78 & 7.10 & TCHEA8 \\
\botrule
\end{tabular}
\end{table}

\begin{table}[!htbp]
\centering
\caption{\textbf{Attribution of the differences in main-text Fig.~6.} Kinetic matrices (simulated $\Del$, or generalized Darken matrices of the simulated or the CALPHAD tracer diffusivities) combined with the simulated or the CALPHAD thermodynamic factor (simulated box size; Fe dependent). Cross-diffusion: extreme deviation of Co and Mn in the Cr-for-Fe diffusion couple, with the sign on the Cr-rich side. Decay times: first crossing of $1/e$ by the norm of the disturbance at a wavelength of 10~$\mu$m, for the partitioning pattern of the potential (Cr, Mn against Co, Ni, Fe) and the segregation observed in cast alloys (Mn, Ni against Co, Cr, Fe). The first row is the full simulated matrix, the last the CALPHAD description.}
\label{tab:s_hybrid}
\small
\begin{tabular}{llrrrr}
\toprule
 & & \multicolumn{2}{c}{Cross-diffusion} & \multicolumn{2}{c}{Decay time (ms)} \\
Kinetics & $\Gam$ & Co (at.\%) & Mn (at.\%) & potential's & observed \\
\midrule
Simulated $\Del$ & simulated & $-0.33$ & $+0.30$ & 1.94 & 0.97 \\
Simulated $\Del$ & CALPHAD & $+0.18$ & $-0.13$ & 0.69 & 2.03 \\
Darken, simulated $D^*$ & simulated & $-0.44$ & $+0.38$ & 2.46 & 0.91 \\
Darken, simulated $D^*$ & CALPHAD & $+0.10$ & $-0.07$ & 0.83 & 1.84 \\
Darken, CALPHAD $D^*$ & simulated & $-0.50$ & $+0.39$ & 2.11 & 0.65 \\
Darken, CALPHAD $D^*$ & CALPHAD & $+0.08$ & $-0.13$ & 0.71 & 1.39 \\
\botrule
\end{tabular}
\end{table}

\clearpage
\note{7: Validation tests}

Supplementary Table~\ref{tab:s_checklist} collects the validation tests of the main text and their outcomes.

\begin{table}[!htbp]
\centering
\caption{\textbf{Validation tests.} Positive definiteness of $\mathbf{S}(0)$, which implies that of $\Hm$, is required by thermodynamic stability. The other tolerances are practical targets chosen for this work and set for MEAM CoCrFeMnNi, and for RHEA the deviations are reported without a target. Deviations refer to the primary estimate of each melt (Green--Kubo\,$\times$\,structure factor, five 32\,000-atom microcanonical replicas for MEAM CoCrFeMnNi and five 54\,000-atom trajectories for RHEA), except for the real-space estimators of $\Gam$, which are compared with the structure-factor values of the replica they use (Supplementary Table~\ref{tab:s_est}). Ranges are over modes.}
\label{tab:s_checklist}
\footnotesize
\begin{tabular*}{\textwidth}{@{\extracolsep{\fill}}p{3.9cm}p{3.3cm}p{5.0cm}p{2.9cm}@{}}
\toprule
Test & Target & MEAM CoCrFeMnNi & RHEA \\
\midrule
Positivity of $\mathbf{S}(0)$ and $\Hm$ & all eigenvalues $>0$ & smallest eigenvalue of $\mathbf{S}(0)$ 0.004; $\Hm$: 2.51--30.9 & smallest eigenvalue of $\mathbf{S}(0)$ 0.002; $\Hm$: 7.95--72.1 \\
$S_{NN}(0)$, matrix fit vs.\ direct extrapolation & agreement within errors & 0.0199(1) vs.\ 0.0200(2) & -- \\
Range of the $k\to0$ fit & Fick eigenvalues within 3\% & $\le2.2\%$ (0.35--0.585~\AA$^{-1}$) & $\le2.1\%$ (0.35--0.45~\AA$^{-1}$) \\
Alternative estimators of $\Gam$ & eigenvalues within 10\% & RDF $\le4\%$; subvolume $\le8\%$; response $\le4.3\%$ & -- \\
Box size & eigenvalues of $\Gam$ within 3\% & $\le1.7\%$ (4\,000 and 13\,500 atoms) & -- \\
Green--Kubo window & Fick eigenvalues within 1\% & $\le0.4\%$ & $\le2.9\%$ \\
Ensemble (NVT vs.\ NVE) & Fick eigenvalues within 3\% & $\le2.4\%$ & -- \\
Time step (0.5 vs.\ 1~fs) & Fick eigenvalues within 3\% & -- & $\le1.9\%$ \\
Size correction & corrected eigenvalues agree & $\le1.4\%$ (4\,000 and 13\,500 atoms) & -- \\
Relaxation method & eigenvalues within 5\% & $\le3.2\%$; patterns within 8$^\circ$ & $-9\%$ to $+7\%$ \\
\botrule
\end{tabular*}
\end{table}

\clearpage
\note{8: Temperature series}

Supplementary Table~\ref{tab:s_temp} lists the results of the temperature series of MEAM CoCrFeMnNi (main-text Fig.~8). Each temperature above 1607~K uses three microcanonical trajectories of 5~ns and 32\,000 atoms at the zero-pressure density of that temperature, analyzed as described in Methods. The tracer diffusivities are averaged over all time origins of the positions stored every 10~ps. The CALPHAD values are for the homogeneous liquid (TCHEA8 and MOBHEA3). To separate the thermodynamic and kinetic contributions to the Darken error, the kinetic matrix and the tracer diffusivities of each temperature were combined with $\Gam$ of every other temperature. The ratio of the full to the Darken eigenvalue then depends only on the temperature of the kinetics. Exchanging $\Gam$ changes it by at most 0.002 for the slowest mode and 0.007 for the fastest. Holding $\Gam$ at 1607~K gives apparent activation energies of 0.51, 0.56, 0.58 and 0.59~eV for the four modes, and holding the kinetics at 1607~K gives 0.18, $-0.02$, $-0.05$ and $-0.09$~eV.

\begin{table}[!htbp]
\centering
\caption{\textbf{Temperature series of MEAM CoCrFeMnNi.} Viscosity $\eta$ (mPa\,s), Yeh--Hummer term $D_{\mathrm{YH}}$, eigenvalues of $\Gam$, finite-size-corrected Fick eigenvalues $\lambda_j$ with the standard error of the last digits in parentheses, corrected tracer diffusivities $D^*$ (Co, Ni, Cr, Fe, Mn), the ratio of the full to the Darken eigenvalue of the slowest and the fastest mode at the simulated box size, and the CALPHAD eigenvalues of $\Gam$ and $\Dm$. Diffusivities in \DunitIn. The values at 1607~K are those of the main text (five replicas).}
\label{tab:s_temp}
\scriptsize
\begin{tabular*}{\textwidth}{@{\extracolsep{\fill}}>{\raggedright\arraybackslash}p{0.7cm}>{\raggedright\arraybackslash}p{0.6cm}>{\raggedright\arraybackslash}p{0.6cm}>{\raggedright\arraybackslash}p{2.1cm}>{\raggedright\arraybackslash}p{2.8cm}>{\raggedright\arraybackslash}p{2.4cm}>{\raggedright\arraybackslash}p{1.1cm}>{\raggedright\arraybackslash}p{3.3cm}@{}}
\toprule
$T$ (K) & $\eta$ & $D_{\mathrm{YH}}$ & $\gamma_j$ & $\lambda_j$ & $D^*$ & $\lambda_1$, $\lambda_4$ / Darken & CALPHAD $\gamma_j$; $\lambda_j$ \\
\midrule
1607 & 7.73 & 0.058 & 0.42, 0.95, 1.45, 2.45 & 1.13(1), 2.14(3), 2.68(3), 4.42(4) & 2.24, 2.15, 1.95, 1.98, 2.34 & 1.29, 0.82 & 0.63, 1.00, 1.18, 1.88; 1.55, 2.66, 3.09, 5.78 \\
1800 & 5.19 & 0.096 & 0.48, 0.92, 1.42, 2.30 & 1.94(3), 3.22(5), 4.11(10), 6.53(8) & 3.57, 3.39, 3.15, 3.14, 3.69 & 1.20, 0.81 & 0.66, 1.00, 1.13, 1.81; 2.31, 3.77, 4.36, 7.84 \\
2000 & 3.86 & 0.143 & 0.56, 0.91, 1.37, 2.17 & 3.12(2), 4.66(1), 5.87(7), 9.33(16) & 5.05, 4.87, 4.57, 4.59, 5.42 & 1.17, 0.84 & 0.68, 1.00, 1.09, 1.75; 3.21, 5.02, 5.83, 10.09 \\
2250 & 2.96 & 0.209 & 0.62, 0.90, 1.33, 2.04 & 4.75(3), 6.56(2), 8.01(11), 12.32(17) & 7.32, 7.03, 6.66, 6.70, 7.84 & 1.10, 0.81 & 0.70, 1.00, 1.06, 1.70; 4.43, 6.70, 7.80, 13.00 \\
2500 & 2.46 & 0.277 & 0.67, 0.89, 1.30, 1.93 & 6.59(6), 8.60(14), 10.64(7), 15.98(4) & 9.73, 9.39, 9.01, 9.01, 10.42 & 1.05, 0.84 & 0.71, 0.98, 1.05, 1.66; 5.69, 8.43, 9.85, 15.93 \\
\botrule
\end{tabular*}
\end{table}

\clearpage
\note{9: Simulations}

Supplementary Table~\ref{tab:s_runs} lists the simulations of this work (main-text Methods).

\begin{table}[!htbp]
\centering
\caption{\textbf{Simulations.} All simulations used periodic cubic boxes and, except for the time-step test, a time step of 1~fs. NVE, microcanonical. NVT, canonical (Nos\'e--Hoover damping time in parentheses). Auxiliary simulations for the liquid mixing enthalpies, pure liquid Ni, the tuning of the semi-grand-canonical boxes and the temperature correction of the size series (one 13\,500-atom trajectory at 2000~K) are described in Methods and Supplementary Notes~3, 4 and 6.}
\label{tab:s_runs}
\footnotesize
\begin{tabular*}{\textwidth}{@{\extracolsep{\fill}}>{\raggedright\arraybackslash}p{4.3cm}lllp{1.7cm}>{\raggedright\arraybackslash}p{3.6cm}@{}}
\toprule
System, purpose & Atoms & $T$ (K) & Ensemble & Length & Recorded \\
\midrule
MEAM CoCrFeMnNi, Fick matrix & 32\,000 & 1607 & NVE & $5\times5$~ns & currents (5~fs), positions (10~ps) \\
MEAM CoCrFeMnNi, ensemble test & 32\,000 & 1607 & NVT (0.1~ps) & 40~ns & currents, positions \\
MEAM CoCrFeMnNi, size series & 4\,000, 13\,500 & 1607 & NVE & $3\times5$~ns each & currents, positions, stress \\
MEAM CoCrFeMnNi, viscosity & 32\,000 & 1607 & NVE & 2~ns & stress (5~fs) \\
MEAM CoCrFeMnNi, temperature series & 32\,000 & 1800--2500 & NVE & $4\times3\times5$~ns & currents, stress (5~fs), positions (10~ps) \\
MEAM CoCrFeMnNi, response test & 2\,048 & 1607 & NVT + exchanges & $8\times10$~ns & composition \\
RHEA, Fick matrix & 54\,000 & 2500 & NVT (1~ps) & $5\times5$~ns & currents, stress (5~fs), density modes, mean-square displacements (1~ps) \\
RHEA, time-step test & 54\,000 & 2500 & NVT (1~ps) & $5\times2.5$~ns & as above, time step 0.5~fs \\
\botrule
\end{tabular*}
\end{table}

{\def\refname{\subsubsection*{SUPPLEMENTARY REFERENCES}}
 \def\bibname{\subsubsection*{SUPPLEMENTARY REFERENCES}}
 
}

\end{document}